\documentclass[preprint,12pt]{elsarticle}
\usepackage{amsmath, amssymb, bm} 
\usepackage{graphicx} 
\usepackage{color}
\usepackage{booktabs} 
\usepackage{hyperref} 
\usepackage[margin=2.5cm]{geometry} %

\newcommand{\nn}{\nonumber} 
\newcommand{\veps}{\varepsilon} 
\newcommand{\ea}{eqnarray}

\journal{Journal of Membrane Science}

\begin{document}

\begin{frontmatter}

%old title: Radial flow through a rejecting boundary: polarization-induced condensation
\title{Beyond concentration polarization in ultrafiltration: phase separation, hysteresis, 
and the limiting flux}

\author[bgu]{Yoav Tsori%\corref{cor1}
} 
\ead{tsori@bgu.ac.il} 
%\cortext[cor1]{Corresponding author.} 
\address[bgu]{Department of Chemical Engineering, Ben-Gurion University of the
Negev, Beer-Sheva, Israel}

%\author[bgu]{Yoav Tsori\corref{cor1}}
%\ead{tsori@bgu.ac.il}
%\cortext[cor1]{Corresponding author.}
%\affiliation[bgu]{organization={Department of Chemical Engineering, Ben-Gurion
%University of the Negev},
%            city={Beer-Sheva},
%            country={Israel}}

\begin{abstract} 
Ultrafiltration of protein and polymer solutions is limited by concentration polarization
and, when the retained solution can separate into two liquid phases, by a dense layer on
the membrane. Existing models either postulate this layer, through a fitted gel
concentration, or treat the polarized solution as a single phase. We study a binary
mixture, modeled by a Flory--Huggins free energy and a square-gradient term, drawn toward a
hollow fiber that rejects one component, as in outside-in filtration. In the
sharp-interface limit, two families of steady states emerge: a polarized state, in which
the rejected component accumulates smoothly, and a condensed state, in which a dense layer,
separated from the dilute phase by an interface, covers the membrane. Both states exist over a window 
of fluxes, bounded by the binodal and spinodal criteria for the onset of fouling, so that
sweeps of the flux trace a hysteresis loop without irreversibility. Under an imposed flux,
the transition appears as a jump of the transmembrane pressure. Under an imposed pressure,
it appears as a drop of the flux, which then saturates at the sealing flux. The sealing
flux generalizes the gel-polarization law, with a constant set by the solubility of the
rejected component. Partial rejection bounds the enrichment at the wall and prevents
condensation below a threshold rejection, however large the flux. Full numerical solutions
at a finite interface width confirm these results. For $\gamma$-crystallin solutions near
their critical temperature, the predicted thresholds lie below a few
$\mathrm{L\,m^{-2}\,h^{-1}}$, with pressure jumps of about $0.25$~bar.
\end{abstract}

%% Keywords: 1 to 7, single words where possible. Highlights (3 to 5 bullets of at
%% most 85 characters) and the graphical abstract (optional) are separate files.

\end{frontmatter}

\section{Introduction}

Ultrafiltration of protein and polymer solutions is limited by the accumulation of the
retained solutes at the membrane. Since the membrane rejects the solute while the solvent
passes, the solute concentration rises toward the membrane surface until back-diffusion
balances its convective delivery, a phenomenon known as concentration polarization. Two
classical descriptions account for the resulting limitation of the flux. In the
gel-polarization model \cite{bdmn_gel_model_1970}, the wall concentration saturates at a
gel concentration $c_g$, at which a deposit forms, and the flux follows the logarithmic law
$J=k\ln(c_g/c_b)$, where $k$ is the mass-transfer coefficient and $c_b$ the bulk
concentration. In the osmotic-pressure model \cite{wijmans_jms1984}, the osmotic
pressure of the polarized solution reduces the effective transmembrane pressure, and a
similar law emerges at high pressure without a gel layer \cite{field_memb2022}. The critical
flux, below which no fouling occurs, and the limiting flux, the largest flux that can be
reached by raising the pressure, organize much of the practice of membrane filtration
\cite{field_jms1995,elimelech_1995,field_jms2006}. 

Neither description treats the dense layer on the membrane as a phase. Many protein and
polymer solutions have a liquid--liquid phase separation (e.g., \cite{benedek_pnas1991}),
and polarization can push the wall composition across the binodal, so that a dense phase
forms on the membrane. In the gel-polarization model, this layer is postulated, and its
concentration is a fitted parameter, which Karode \cite{karode_jms2000} identified with
the dense branch of the binodal. The osmotic-pressure model, and recent colloidal models
of polarization and deposition
\cite{bacchin_ces2002,ferreira_csa2022,ferreira_ces2023,bacchin_jms2026,park_jcp2026},
keep a single phase, or exclude phase separation explicitly, since it would require the
dynamics of an interface between the separated phases \cite{ferreira_csa2022}. As a
result, two criteria compete for the onset of the dense layer: the spinodal of the
polarized solution \cite{bacchin_ces2002} and the fluid branch of fluid--solid coexistence
\cite{park_jcp2026}. The hysteresis observed in filtration has been attributed to
irreversible processes, such as the consolidation of a cake or a gel
\cite{chen_jms1997,sim_jms2014,mondal_jfe2020}. What is missing is a theory of steady
states in which a condensed layer on the membrane coexists with the polarized solution
across a front. These connections are discussed in detail in Sec.~\ref{sec:conclusions}.

The interfacial problem is inherent to microfluidic pervaporation, where solvent leaves a
channel through a membrane, and the accumulated solutes can cross the phase diagram
\cite{daubersies_lc2013,bacchin_chemrev2022}. Schindler and Ajdari
\cite{schindler_epje2009} described such profiles with local equilibrium and sharp
interfaces at bulk coexistence. Phase-ordering theory uses the same sharp-interface limit
of a Cahn--Hilliard model to follow fronts between stable and metastable phases
\cite{evans_epl1997}. In both cases, however, the fronts move: the channels of
microevaporators are dead-ended, and phase ordering follows a quench. A rejecting membrane
fed from an open bath allows stationary fronts.

In a previous work \cite{tsori_arxiv2026}, we showed that a diffusive flux through a permeable inner
boundary drives condensation in a radial geometry, with a front whose position is selected
by a logarithmic radial field. Here we study the case relevant to ultrafiltration, in which
many modules use hollow fibers operated outside-in, so that the feed is drawn radially
toward the fiber. We consider a binary mixture with a miscibility gap and a fiber that
rejects one component with a rejection coefficient $\sigma$.
In the limit of a sharp interface, the composition profile follows from algebraic relations, and the 
steady states fall into two families: a polarized state, in which the 
rejected component accumulates smoothly toward the membrane, and a condensed state, in
which a finite layer of the dense phase covers the membrane. Over a window of fluxes, both states
exist. The two onset criteria of the literature are the two edges of this window, and a
sweep of the flux traces a hysteresis loop that requires no irreversibility. At higher
fluxes, the condensed layer grows until it seals the membrane. 
The sealing flux is the limiting flux, and its dependence on the feed generalizes the gel-polarization
law, which it recovers for a dilute feed, with a constant set by the solubility of the rejected
component rather than by the composition of the deposit. Under an imposed flux, the transition between the two 
states appears as a jump of the transmembrane pressure. For partial rejection, a condensed layer
forms only above a threshold rejection, whatever the flux. Full numerical solutions at a
finite interface width confirm these results, and estimates for solutions of
$\gamma$-crystallin show that the predicted thresholds and pressure jumps are within
experimental reach.

Section~\ref{sec:model} presents the model. Section~\ref{sec:large_scale} derives the
steady states in the sharp-interface limit, their pressure response, and the effect of
partial rejection, and Sec.~\ref{sec:phase_lines} collects them in state diagrams.
Section~\ref{sec:numerics} compares these results with full numerical solutions,
Sec.~\ref{sec:experiments} estimates physical quantities and proposes experiments, and
Sec.~\ref{sec:conclusions} discusses the results in the context of the membrane
literature.

\section{Model} \label{sec:model}

The system is a binary mixture that fills an annulus of depth $w$, between an inner radius
$r=a$ and an outer radius $r=L$. Fluid is withdrawn
through the inner boundary at a volumetric rate $Q$. We denote by $\psi$ the volume
fraction of the heavy (condensable) component. For an incompressible mixture, the radial
volume-averaged velocity follows from conservation,
\begin{equation}\label{eq:u_r} 
u_r(r)=-\frac{\alpha}{r},\qquad \alpha\equiv\frac{Q}{2\pi w}, 
\end{equation} 
so that $\alpha>0$ corresponds to suction. The continuity equation for $\psi$ is 
\begin{eqnarray} 
\frac{\partial\psi}{\partial
t}+\nabla\cdot\bm{j}&=&0,\label{eq:flux}\\
\bm{j}&=&\psi\bm{u}-M(\psi)\nabla\mu.\nn
\end{eqnarray} 
The flux $\bm{j}$ has contributions due to advection and diffusion. We write the mobility
as $M(\psi)=M_0\,m(\psi)$ and use a symmetric form $m(\psi)=\psi(1-\psi)$.  In the dilute
limit, $\psi\ll1$, $m=\psi$ and $M_0$ is the solute diffusivity $D$. The exchange chemical
potential is $\mu=\delta F/\delta \psi$, where $F$ is the Flory--Huggins free energy with a
square-gradient term, 
\begin{\ea}\label{eq:F}
F&=&\frac{k_BT}{v_0}\int\Big[f_b(\psi)+\tfrac12B(\nabla\psi)^2\Big]\,d^3r,\\
f_b(\psi)&=&\psi\ln\psi+(1-\psi)\ln(1-\psi)+\chi\psi(1-\psi),\nn 
\end{\ea} 
where $v_0$ is a molecular volume, $\chi$ the Flory parameter, and $B$, of order
$v_0^{2/3}$, sets the interfacial width. Both components occupy one lattice site of volume
$v_0$, which makes $f_b$ symmetric under $\psi\to1-\psi$; results that rely on this
symmetry are noted as such. In units of $k_BT/v_0$, the exchange chemical potential is 
\begin{equation}\label{eq:mu} 
\mu=\frac{\delta F}{\delta\psi}=f_b'(\psi)-B\nabla^2\psi,
\qquad f_b'(\psi)=\ln\frac{\psi}{1-\psi}+\chi(1-2\psi). 
\end{equation} 
Coexisting ``gas'' and liquid phases, of compositions $\psi_g<\psi_l$ (the gas and liquid
binodals), have equal exchange chemical potentials and equal osmotic pressures, 
\begin{equation}\label{eq:coex} f_b'(\psi_g)=f_b'(\psi_l)\equiv\mu_{\rm coex},\qquad
\Pi(\psi_g)=\Pi(\psi_l), 
\end{equation} 
where the osmotic pressure is given by 
\begin{equation}\label{eq:Posm} 
\Pi\equiv\psi f_b'-f_b=-\ln(1-\psi)-\chi\psi^2.
\end{equation} 
In this symmetric model, the critical point is at $\psi_c=1/2$, $\chi_c=2$. For $\chi>2$,
the binodals, $\psi_g<1/2<\psi_l=1-\psi_g$, solve 
\begin{equation}\label{eq:binodal} \ln\frac{\psi}{1-\psi}=\chi(2\psi-1), 
\end{equation} 
and the gas and liquid spinodals, $\psi_s^-$ and $\psi_s^+$, where $f_b''=0$, are 
\begin{equation}\label{eq:spinodal} 
\psi_s^{\mp}=\tfrac12\Big(1\pm\sqrt{1-2/\chi}\,\Big).
\end{equation} 
From here on, lengths are measured in units of the inner radius $a$, so that the inner
boundary is at $r=1$ and the outer one at $r=L$, with $L$ standing for $L/a$.

The inner boundary rejects the heavy component with rejection coefficient $\sigma\in[0,1]$
\cite{staverman_rtc1951}: the permeate carries it at composition $(1-\sigma)\psi_a$, where
$\psi_a$ is the composition at the wall, i.e., $\psi_a=\psi(1)$. The heavy component
crosses the boundary only by convection, so that, in physical units, with
$u_r(a)=-\alpha/a$ from Eq.~\eqref{eq:u_r}, 
\begin{equation}\label{eq:sigma_bc} 
j_r(1)=-\frac{\alpha}{a}\,(1-\sigma)\psi_a .
\end{equation} 
Here $j_r$ is a volume flux of the heavy component per unit area, with the dimensions of a
velocity, as is $\alpha/a$. The remaining conditions are $\psi'(1)=\psi'(L)=0$ and $\psi(L)=\psi_0$.

In an axisymmetric steady state, Eq.~\eqref{eq:flux} reduces to
$r^{-1}d(rj_r)/dr=0$, so that $rj_r$ is constant and equal to its value at the wall. With
Eqs.~\eqref{eq:u_r} and \eqref{eq:flux}, we find, in dimensionless units, 
\begin{equation}\label{eq:caseB} 
\frac{\partial\mu}{\partial r}=-\frac{\mathcal{A}}{r}\,g(\psi), 
\end{equation} 
where 
\begin{equation} 
g(\psi)\equiv\frac{\psi-\psi^*}{m(\psi)}, \qquad\psi^*\equiv(1-\sigma)\,\psi_a, 
\end{equation} 
and the dimensionless flux is  
\begin{equation}\label{eq:A} 
\mathcal{A}\equiv\frac{\alpha}{M_0}. 
\end{equation}
Here $\psi^*$ is the composition of the permeate, and $\alpha\psi^*$ is the net inward
flux of the heavy component. Two limits are immediate. For $\sigma=0$, the uniform profile
$\psi=\psi_0$ solves Eq.~\eqref{eq:caseB}: a transparent boundary produces no
polarization. For $\sigma=1$, the total flux vanishes: the heavy component is at rest, and
diffusion balances its advective delivery exactly.

\section{Results in the sharp-interface limit} \label{sec:large_scale}

The governing equation, Eq.~\eqref{eq:caseB}, contains a third-order spatial derivative,
since the dimensionless chemical potential is $\mu=f_b'-\veps\nabla^2\psi$. Here,
$\veps\equiv B/a^2$ is the squared ratio of a molecular length to the inner radius $a$;
for a macroscopic system, $\veps\ll1$. The sharp-interface limit neglects the gradient
term away from interfaces and is the zeroth order of an expansion in $\sqrt{\veps}$. It is valid when the interfacial width is small compared with the front
radius $R$, with the thickness $R-1$ of a condensed layer, and with the distance over
which $\psi$ varies. It therefore breaks down for thin layers at the wall and near
spinodal points. Section~\ref{sec:numerics} tests it against full numerical solutions.

Away from interfaces, the gradients are negligible and $\mu\approx f_b'(\psi)$, so that
Eq.~\eqref{eq:caseB} can be integrated to give 
\begin{equation}\label{eq:G_relation} 
G\big(\psi(r)\big)=G(\psi_0)+\mathcal{A}\ln(L/r),
\end{equation} 
where 
\begin{equation} 
G(\psi)=\int^{\psi}\frac{f_b''(\psi')\,m(\psi')}{\psi'-\psi^*}\,d\psi' .
\end{equation} 
$G$ depends on the permeate composition $\psi^*$, and hence on the unknown wall
composition. For the Flory--Huggins form of $f_b$, 
\begin{\ea}\label{eq:Gc}
G(\psi)&=&\chi\psi^2+2\chi(\psi^*-1)\,\psi+N(\psi^*)\ln(\psi-\psi^*),\\
N(\psi)&=&1-2\chi\psi(1-\psi).\nn 
\end{\ea} 

\subsection{The polarized and condensed states, and the bound on enrichment in steady
state} \label{sec:bound}

The bath at $r=L$ is a stable gas with composition $\psi_0$. A \emph{polarized} state is gas
everywhere: the composition $\psi(r)$ rises smoothly toward the wall without a front, and
the wall composition stays below the gas spinodal. In a \emph{condensed} state, a liquid
layer lies at the wall, between $r=1$ and a front at $r=R$, with the gas outside.

In the polarized state, a single branch spans $1\le r\le L$, and Eq.~\eqref{eq:G_relation}
at $r=1$ gives 
\begin{equation}\label{eq:polarized} 
G(\psi_a;\psi^*)=G(\psi_0;\psi^*)+\mathcal{A}\ln L.
\end{equation} 

\paragraph{The bound on enrichment} In steady state, $\psi^*<\psi_0$, i.e.,
$\psi_a<\psi_0/(1-\sigma)$. Suppose
instead that $\psi_0\le\psi^*$. Near $r=L$, Eq.~\eqref{eq:caseB} then gives
$\partial_r\mu\ge0$, so that $\psi$ decreases inward on the gas branch, and
$\psi(r)\le\psi_0$ for $r<L$. In particular
$\psi_a\le\psi_0\le\psi^*=(1-\sigma)\psi_a<\psi_a$, a contradiction. Partial rejection
caps the enrichment at $1/(1-\sigma)$. In terms of mass balance, the permeate must be
leaner than the bath, with the difference carried back to the bath by diffusion.

\subsection{The two branches and the jump of $G$}\label{sec:jump}

In a condensed state, the liquid layer $1<r<R$ is bounded by a front of width
$O(\sqrt{\veps})$. Across it, Eq.~\eqref{eq:caseB} changes $\mu$ by
$O(\mathcal{A}\sqrt{\veps}/R)$ only. In the sharp-interface limit, therefore, $\mu$ is
constant across the front, $\mu(R)=\mu_{\rm coex}$. For a symmetric form of $f_b$, the
coexistence chemical potential is $\mu_{\rm coex}=0$. The gas branch ends at $\psi_g$
while the liquid branch begins at $\psi_l$, the coexisting compositions of
Eq.~\eqref{eq:coex}.

Equation~\eqref{eq:G_relation} on the two branches, with the gas branch anchored at $r=L$
and the liquid branch at $r=R$, gives 
\begin{eqnarray}
G(\psi_g;\psi^*)-G(\psi_0;\psi^*)&=&\mathcal{A}\ln(L/R),\label{eq:gas_branch}\\
G(\psi_a;\psi^*)-G(\psi_l;\psi^*)&=&\mathcal{A}\ln R .\label{eq:liquid_branch}
\end{eqnarray} 
These are two equations for two unknowns, $R$ and $\psi_a$ (through $\psi^*$). On the
gas branch, $G(\psi(r))=G(\psi_g)+\mathcal{A}\ln(R/r)$, and on the liquid branch,
$G(\psi(r))=G(\psi_l)+\mathcal{A}\ln(R/r)$. The two integration constants thus differ by
the jump of $G$ across the front, $[G]\equiv G(\psi_l;\psi^*)-G(\psi_g;\psi^*)$, given
explicitly for the Flory--Huggins $f_b$ in the Supplementary Material (SM), Eq.~(S3).
Although the compositions on the two sides of the front are $\psi_g$ and $\psi_l$ for any
$\sigma$ and any mobility, $[G]$ does not vanish when $\sigma<1$: for $\psi^*>0$, $G$ is not
a function of $\mu$ and $\Pi$ alone. The sum of Eqs.~\eqref{eq:gas_branch} 
and \eqref{eq:liquid_branch} eliminates $R$: 
\begin{equation}\label{eq:condensed_root} 
G(\psi_a;\psi^*)=G(\psi_0;\psi^*)+\mathcal{A}\ln L+[G]. 
\end{equation} 
Compared with Eq.~\eqref{eq:polarized}, the condensed state is a root of the same
equation, shifted by $[G]$.

%\subsection{Explicit solution in terms of the wall composition} \label{sec:parametric}

Equations~\eqref{eq:gas_branch} and \eqref{eq:liquid_branch} can be used to find $R$ and
$\mathcal{A}$ as functions of the wall composition $\psi_a$: $\psi^*$ is then known,
and Eq.~\eqref{eq:condensed_root} gives the flux, 
\begin{equation}\label{eq:A_of_psia} 
\mathcal{A}(\psi_a)=\frac{1}{\ln
L}\Big[G(\psi_a;\psi^*)-G(\psi_0;\psi^*)-[G]\Big], 
\end{equation} 
and Eq.~\eqref{eq:gas_branch} gives the front, 
\begin{equation}\label{eq:R_of_psia} 
\ln R(\psi_a)=\ln L-\frac{G(\psi_g;\psi^*)-G(\psi_0;\psi^*)}{\mathcal{A}(\psi_a)} . 
\end{equation} 
The polarized branch is Eq.~\eqref{eq:A_of_psia} without $[G]$, for wall compositions
below the gas spinodal, $\psi_a<\psi_s^-$. A condensed state with the front inside the
annulus requires $R\ge1$, which holds for $\psi_a\ge\psi_l$. Multiple solutions at a given
flux would appear as a non-monotonic $\mathcal{A}(\psi_a)$.

\paragraph{A necessary condition on the rejection} On the liquid branch, $\psi>\psi^*$ and
$f_b''>0$, so that $\psi$ increases inward from the front: $\psi_a>\psi_l$. Together with
the bound of Sec.~\ref{sec:bound}, this shows that a condensed state requires
$\psi_l<\psi_0/(1-\sigma)$, or 
\begin{equation}\label{eq:sigma_c} 
\sigma>\sigma_l\equiv1-\frac{\psi_0}{\psi_l}.
\end{equation} 
The condition is independent of the flux. It demands strong rejection: $\sigma_l=0.94$ for
a dilute feed with $\psi_0=0.05$ and $\chi=2.5$.

\subsection{The special case of full rejection, $\sigma=1$} \label{sec:full_rejection}

We now consider full rejection, $\sigma=1$. Then $\psi^*=0$, $G$ no longer depends on the
wall composition, and the two branch equations decouple. With $\psi^*=0$, $G'=f_b''(1-\psi)$,
so that $G$ equals the exchange chemical potential minus the osmotic pressure, up to a
constant,
\begin{equation}\label{eq:G_mu_Pi} 
G=\mu-\Pi+{\rm const},
\end{equation} 
for any form of $f_b$. For the Flory--Huggins free energy, the constant is $-\chi$, and 
\begin{equation}
G=\ln\psi-2\chi\psi+\chi\psi^2. \nn
\end{equation} 
The front position follows explicitly from Eq.~\eqref{eq:gas_branch}, 
\begin{equation}\label{eq:R0} 
R_0=L\exp\!\left(-\frac{\Delta G}{\mathcal{A}}\right),
\qquad \Delta G\equiv G(\psi_g)-G(\psi_0), 
\end{equation} 
and Eq.~\eqref{eq:liquid_branch} then gives $\psi_a$. The front lies inside the annulus,
$R_0\ge1$, when $\mathcal{A}\ge\mathcal{A}_{\min}$, with the sharp-interface
threshold 
\begin{equation}\label{eq:A_min} 
\mathcal{A}_{\min}=\frac{\Delta G}{\ln L}. 
\end{equation}
%

%\subsubsection{One constant across the front}\label{sec:one_constant}

Both $\mu$ and $\Pi$ are continuous across an interface in local equilibrium. By
Eq.~\eqref{eq:G_mu_Pi}, so is $G$, and therefore $[G]=0$ for any $f_b$. The whole condensed profile, gas and 
liquid, lies on the single curve given by Eq.~\eqref{eq:G_relation}, and
Eq.~\eqref{eq:condensed_root} becomes 
\begin{equation}\label{eq:one_root_eq} 
G(\psi_a)=G(\psi_0)+\mathcal{A}\ln L ,
\end{equation} 
the same equation as for the polarized state. The values of $\psi_a$ in the polarized and
condensed states are different roots of Eq.~\eqref{eq:one_root_eq}: a gas root, below the
gas spinodal ($\psi_a<\psi_s^-$), and a liquid root, above the liquid spinodal
($\psi_a>\psi_s^+$), with $\psi_s^\mp$ from Eq.~\eqref{eq:spinodal}.

\begin{figure*}[htbp] 
\centering 
\includegraphics[width=1\textwidth]{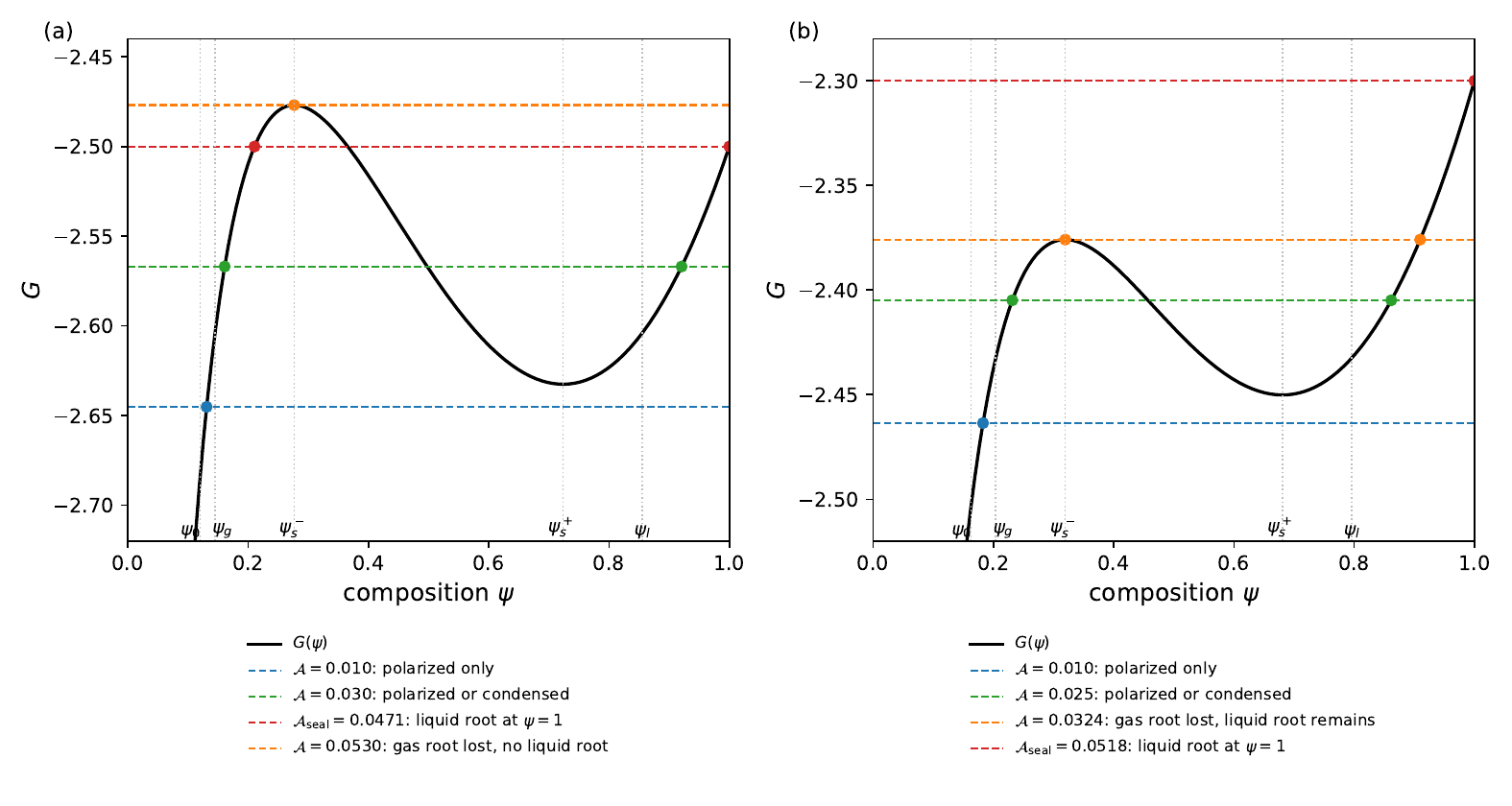}
\caption{The curve $G(\psi)$ of Eq.~\eqref{eq:G_mu_Pi} and flux levels of
Eq.~\eqref{eq:one_root_eq}, $G(\psi_0)+\mathcal{A}\ln L$ (dashed), for (a) example I
($\chi=2.5$, $\psi_0=0.12$) and (b) example II ($\chi=2.3$, $\psi_0=0.163$), both with
$L=50$. Each crossing of a level with the curve is a steady state with wall composition
$\psi_a=\psi$: crossings to the left of the gas spinodal $\psi_s^-$ are polarized states,
and crossings to the right of the liquid spinodal $\psi_s^+$ are condensed states. $G$ has
a maximum at $\psi_s^-$, a minimum at $\psi_s^+$, and ends at $G(1)=-\chi$. The two panels
differ in the order of the maximum and $G(1)$ (Sec.~\ref{sec:sealing}). (a) For $\chi>\chi_\times$, the maximum
lies above $G(1)$: the liquid crossing reaches $\psi=1$ (sealing, $\mathcal{A}_{\rm
seal}=0.0471$) before the level reaches the maximum ($\mathcal{A}=0.0530$), and beyond
that level, no steady state exists. (b) For $\chi<\chi_\times$, the maximum lies below
$G(1)$: when the gas root is lost ($\mathcal{A}=0.0324$), the level still crosses the
liquid branch ($\psi_a=0.910$), so that an upward sweep jumps to a condensed state, which
seals later, at $\mathcal{A}_{\rm seal}=0.0518$. Dotted vertical lines mark $\psi_0$, the
binodals, and the spinodals.} 
\label{fig:G_levels} 
\end{figure*}

\subsubsection{The graphical construction}\label{sec:graph_const}

Equation~\eqref{eq:one_root_eq} for $\psi_a$ can be solved by a graphical construction.
To be concrete, we examine two points in the phase diagram: example I, with $\chi=2.5$ and
$\psi_0=0.12$, and example II, with $\chi=2.3$ and $\psi_0=0.163$. Figure~\ref{fig:G_levels}
shows the curves $G(\psi)$ on the left-hand side of Eq.~\eqref{eq:one_root_eq}
for the two cases: they rise to a local maximum at the gas
spinodal $\psi_s^-$, fall to a local minimum at the liquid spinodal $\psi_s^+$, and rise
again up to $\psi=1$. An increase of the flux raises the level $G(\psi_0)+\mathcal{A}\ln
L$ on the right-hand side of Eq.~\eqref{eq:one_root_eq}, and each crossing of this
horizontal level with the curve is a solution for $\psi_a$. The thresholds are where roots
appear or disappear, or where a special composition is reached. Table~\ref{tab:psi_thresholds}
lists these thresholds for example I.
\begin{table}[htbp] 
\centering 
\begin{tabular}{llc} 
\toprule 
$\psi_a$ & meaning & $\mathcal{A}$ from
Eq.~\eqref{eq:one_root_eq}\\ 
\midrule 
$\psi_s^+$ & liquid root appears & 0.0132\\ $\psi_l$
& front leaves the wall, $R_0=1$ & 0.0205\\ $1$ & sealing & 0.0471\\ $\psi_s^-$ & gas root
disappears (polarized state ends) & 0.0530\\ 
\bottomrule 
\end{tabular} 
\caption{Thresholds of the wall composition in example I, and the corresponding fluxes.}
\label{tab:psi_thresholds} 
\end{table}
When $\mathcal{A}$ is between $0.0132$ and $0.0205$, the liquid root exists, but the front
would lie inside the bore. The condensed state is then a film pinned at the wall, which
the sharp-interface theory cannot resolve.

\begin{figure*}[htbp] 
\centering 
\includegraphics[width=1\textwidth]{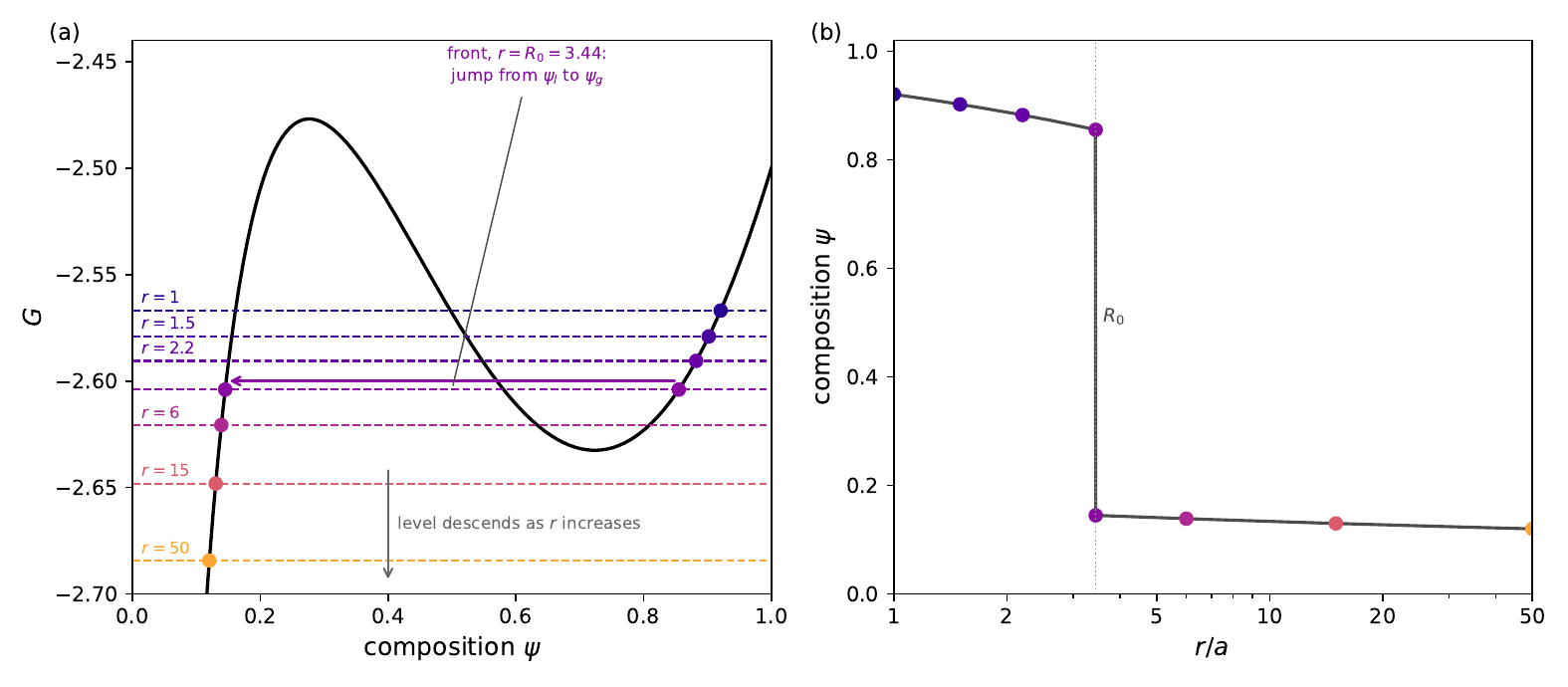}
\caption{Graphical construction of a condensed profile, in example I ($\chi=2.5$,
$\psi_0=0.12$, $L=50$) at $\mathcal{A}=0.030$ and $\sigma=1$. (a) At each radius,
Eq.~\eqref{eq:G_relation} sets a level $G(\psi_0)+\mathcal{A}\ln(L/r)$ (dashed), which
descends from its wall value at $r=1$ to $G(\psi_0)$ at $r=L$. Inside the front, the
profile takes the liquid crossing, and outside it the gas crossing. At $r=R_0=3.44$, the
level reaches the binodal height, $G(\psi_l)=G(\psi_g)$, and the profile jumps between the
two crossings. (b) The profile, with the same points.} 
\label{fig:construction}
\end{figure*}

\begin{figure}[htbp]
\centering 
\includegraphics[width=0.97\textwidth]{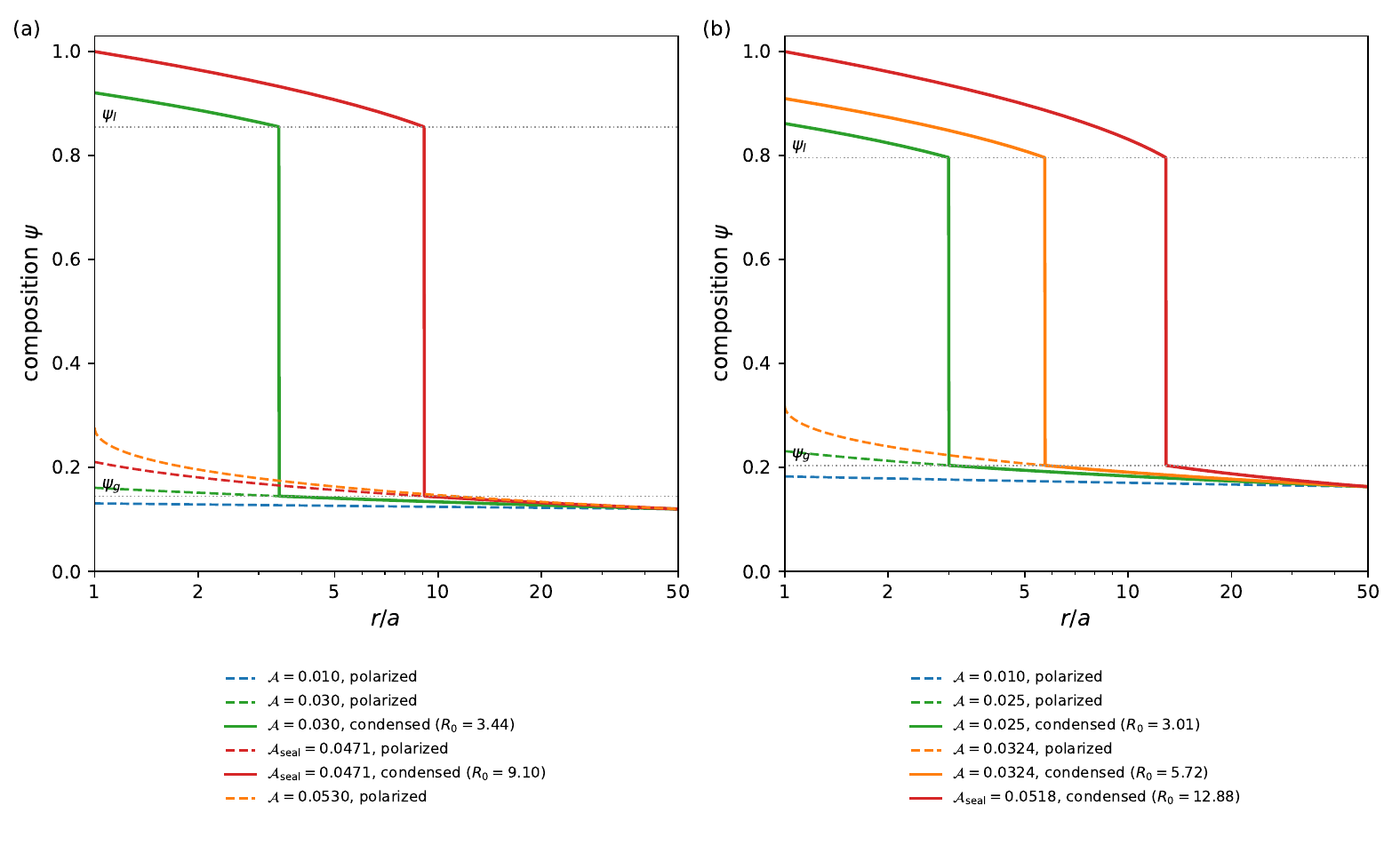}
\caption{Composition profiles in the sharp-interface limit, at the flux levels
of Fig.~\ref{fig:G_levels} and in the same colors: (a) example I ($\chi=2.5$,
$\psi_0=0.12$) and (b) example II ($\chi=2.3$, $\psi_0=0.163$), both with $L=50$. Dashed
lines are polarized states, in which $\psi$ rises smoothly toward the wall. Solid lines
are condensed states, with a liquid layer between the wall and the front at $R_0$
[Eq.~\eqref{eq:R0}], where $\psi$ jumps from the gas binodal $\psi_g$ to the liquid
binodal $\psi_l$. Only the states that exist at each flux are drawn. (a) At
$\mathcal{A}=0.010$ only the polarized state exists; at $0.030$ both do; at sealing, the
condensed layer reaches $\psi=1$ at the wall, while the polarized state persists; at
$0.0530$ the condensed state has sealed, and the polarized state ends with the wall at the
gas spinodal. (b) At $0.010$ only the polarized state exists; at $0.025$ and at $0.0324$,
the end of the polarized state, both do; at sealing, only the condensed state remains. The
value of each curve at $r=1$ is the corresponding crossing in Fig.~\ref{fig:G_levels}.}
\label{fig:profiles} 
\end{figure}

Figure~\ref{fig:construction} shows the profiles resulting from this picture. At radius
$r$, Eq.~\eqref{eq:G_relation} sets the level at $G(\psi_0)+\mathcal{A}\ln(L/r)$, which
descends from its wall value at $r=1$ to $G(\psi_0)$ at $r=L$, and the crossing traces
$\psi(r)$. A polarized profile follows the gas-branch crossing all the way down to
$\psi_0$. A condensed profile starts at the liquid crossing at sufficiently large fluxes.
When the descending level
reaches the binodal height, $G(\psi_l)=G(\psi_g)$, the profile jumps across to the gas
crossing, at the front $R_0$, and then follows the gas crossing. Figure~\ref{fig:profiles}
shows $\psi(r)$ with different values of $\mathcal{A}$: each curve has the color of its
level in Fig.~\ref{fig:G_levels}, and its value at $r=1$ is that level's crossing.

What fixes the compositions at the front? They follow from equal $\mu$ and $\Pi$ in the two 
phases, Eq.~\eqref{eq:coex}. For the symmetric $f_b$, they are the binodals, $\psi_g$ and 
$\psi_l=1-\psi_g$. The flux determines where the jump occurs, but not the values of $\psi$ at the jump.
The front position follows from the gas branch, Eq.~\eqref{eq:gas_branch}: the gas
profile, anchored at the bath, must reach $\psi_g$ at the front, which gives $R_0$,
Eq.~\eqref{eq:R0}. Graphically, $R_0$ is the radius at which the descending level reaches
the binodal height. The wall composition of a condensed state then follows from the liquid
branch, Eq.~\eqref{eq:liquid_branch}.

These equations only say which states exist at a given flux, not which one the system is
in. Where both exist, both are steady solutions, and the choice is made by history. When
the flux is raised from a polarized state, the system stays polarized until the polarized
branch ends. When it is lowered from a condensed state, the system stays condensed until
the condensed branch ends. Within the bistable window, a large enough perturbation, such
as a liquid nucleus at the wall, would switch the state. The present model does not
include this mechanism.

\begin{figure}[htbp] 
\centering 
\includegraphics[width=1\textwidth]{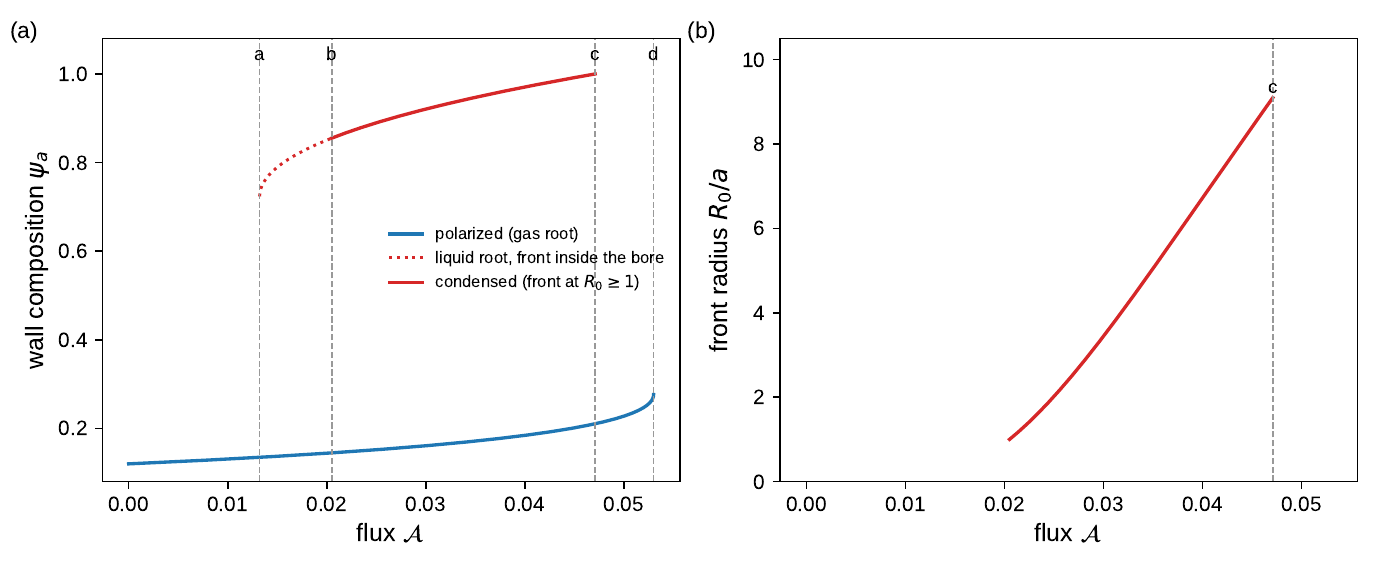}
\caption{(a) Wall composition $\psi_a$ against the flux in example I. The polarized branch
(blue) ends where the wall reaches the gas spinodal (d). The condensed branch (red) begins
where the liquid root appears (a). Its front lies inside the bore (dotted) until it leaves
the wall (b), and the branch ends at sealing (c), where $\psi_a=1$. The
$\mathcal{A}$-values of the thresholds follow from Eq.~\eqref{eq:one_root_eq}: a,
$0.0132$; b, $0.0205$; c, $0.0471$; d, $0.0530$. Between b and c both states exist. (b)
The front radius $R_0$ on the condensed branch, from the wall (b) to sealing (c), where
$R_0=9.1$. The dotted part of (a) is not resolved in the sharp-interface limit.}
\label{fig:bifurcation} 
\end{figure}

Figure~\ref{fig:bifurcation} shows the two branches, and the thresholds between them, as
functions of the flux. Table~\ref{tab:behavior_flux} summarizes the states of the two
examples in the sharp-interface limit.
\begin{table}[htbp] 
\centering 
\begin{tabular}{lll} 
\toprule 
& example I ($\chi=2.5$) & example II
($\chi=2.3$)\\ 
\midrule polarized only & $\mathcal{A}<0.0205$ & $\mathcal{A}<0.0180$\\
both (history decides) & $0.0205<\mathcal{A}<0.0471$ & $0.0180<\mathcal{A}<0.0324$\\ one
state only & polarized, $0.0471<\mathcal{A}<0.0530$ & condensed,
$0.0324<\mathcal{A}<0.0518$\\ no steady state & $\mathcal{A}>0.0530$ &
$\mathcal{A}>0.0518$ (sealed)\\ 
\bottomrule 
\end{tabular} 
\caption{States and flux ranges for examples I and II, in the sharp-interface limit.}
\label{tab:behavior_flux} 
\end{table}

\subsubsection{Sealing and the gel-polarization law}\label{sec:sealing}

Because $G(1)$ is finite, the liquid root of Eq.~\eqref{eq:one_root_eq} reaches $\psi_a=1$
at a finite flux. At $\psi=1$, no light component (solvent) is left to carry the imposed flow to the
wall: the layer seals the membrane, and at a fixed withdrawal rate no steady state exists
beyond this flux. The order of the two thresholds, sealing and the end of the polarized state,
depends only on $\chi$, through the sign of $G(\psi_s^-)-G(1)$, and changes at
$\chi_\times\simeq2.455$ for the $f_b$ in Eq.~\eqref{eq:F}. For $\chi<\chi_\times$, as in example II,
the polarized state ends first, and an upward sweep jumps to a condensed state, which seals at
a higher flux [Fig.~\ref{fig:G_levels}(b)]. For $\chi>\chi_\times$, as in example I, the
condensed state seals \emph{before} the polarized state ends [Fig.~\ref{fig:G_levels}(a)]:
an upward sweep stays polarized until $0.0530$, after which no steady state exists at a
fixed flux.

With $\psi_a=1$ in Eq.~\eqref{eq:one_root_eq}, the sealing flux is, for any form of $f_b$, 
\begin{equation}\label{eq:A_seal} 
\mathcal{A}_{\rm seal}\ln L=G(1)-G(\psi_0).
\end{equation} 
The result is exact in the sharp-interface limit. For the symmetric Flory--Huggins $f_b$,
$G(1)=-\chi$ and 
\begin{equation}\label{eq:A_seal_sym} 
\mathcal{A}_{\rm seal}\ln
L=\ln\frac{e^{-\chi}}{\psi_0}+\chi\psi_0(2-\psi_0). 
\end{equation} 
In example I, condensation sets in at $\mathcal{A}_{\min}=0.0205$ and the wall seals at
$0.0471$. Both thresholds depend on the feed only through $G(\psi_0)$, which cancels in their 
difference. Since $G(\psi_g)=G(\psi_l)$, the range of fluxes over which a condensed layer exists is a 
property of the mixture and the geometry alone:
\begin{equation}\label{eq:seal_minus_min} 
\mathcal{A}_{\rm seal}-\mathcal{A}_{\min}=\frac{G(1)-G(\psi_l)}{\ln L}=0.027 . 
\end{equation} 
A change in the feed shifts both thresholds by the same amount, a prediction that can be tested by 
measuring both at several feeds.

\begin{figure}[htbp] 
\centering 
\includegraphics[width=0.58\textwidth]{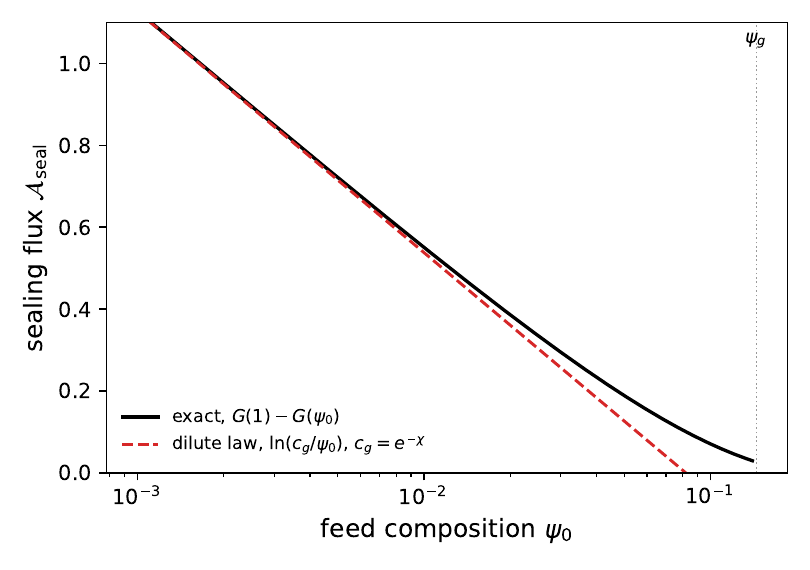}
\caption{Sealing flux against the feed composition for $\chi=2.5$, $L=50$: exact,
Eq.~\eqref{eq:A_seal_sym} (solid), and the dilute gel-polarization law,
Eq.~\eqref{eq:gel_law} (dashed). On the semi-logarithmic axis, the dilute law is a straight
line with slope $-1/\ln L$. It holds for dilute feeds and fails as the feed approaches the gas binodal 
$\psi_g$.} 
\label{fig:gel_law}
\end{figure}

\paragraph{The gel-polarization law} For a dilute feed, $\psi_0\ll 1$,
Eq.~\eqref{eq:A_seal_sym} reduces to
\begin{equation}\label{eq:gel_law} 
\mathcal{A}_{\rm seal}\simeq\frac{1}{\ln
L}\ln\frac{c_g}{\psi_0}, \qquad c_g=e^{-\chi}. 
\end{equation} 
In physical units, with $M_0=D$, the sealing flux is $Q_{\rm seal}=2\pi
wD\ln(c_g/c_b)/\ln(L/a)$: the radial form of the classical gel-polarization limiting flux,
$J_{\lim}=k\ln(c_g/c_b)$. Here, the mass-transfer coefficient $k$ is replaced by
$D/[a\ln(L/a)]$. In that model, the ``gel concentration'' $c_g$ is a fitted constant,
which is the main criticism of it \cite{elimelech_1995,bacchin_ces2002}.
Here, it is derived: $c_g=e^{-\chi}$ is the solubility of the heavy component in the
limit of strong segregation, the low-temperature limit of the dilute branch of the binodal. Figure~\ref{fig:gel_law} compares the two over a wide range of feeds. The exact
sealing flux follows the dilute law for dilute feeds. As the feed approaches the gas binodal, the
correction $\chi\psi_0(2-\psi_0)$ in Eq.~\eqref{eq:A_seal_sym} grows, and the exact
sealing flux lies above the dilute law.  Near coexistence, the difference is qualitative. The dilute law gives 
a limiting flux that vanishes when the feed composition reaches $c_g$, and becomes negative beyond 
it. For $\chi=2.5$, $c_g=0.082$, which is still inside the one-phase region, below the gas binodal
$\psi_g=0.145$. The exact sealing flux, on the other hand, remains positive for every
feed up to the binodal. At $\psi_0=\psi_g$, where $G(\psi_0)=G(\psi_l)$, it equals
$[G(1)-G(\psi_l)]/\ln L=0.027$, Eq.~\eqref{eq:seal_minus_min}. For a heavy component of $N$
segments, the logarithmic law persists, with a prefactor $1/N$ and a solubility
$c_g=e^{N(1-\chi)-1}$ (SM, Sec.~S7).

\subsection{The pressure response} \label{sec:pressure_flux}

Experiments impose either the flux or the transmembrane pressure and record the other. The
two are connected by the volume-flux equation of Kedem and Katchalsky \cite{kedem_bba1958}
[their Eq.~(31)], $J=L_p(\Delta p-\sigma\Delta\pi)$, here with $\sigma=1$, where $J$ is the permeate volume flux (volume per 
unit area and time), $L_p$ the hydraulic permeability of the membrane, defined by the pure-solvent 
flux $J=L_p\Delta p$, $\Delta p$ the transmembrane pressure, and $\Delta\pi$ the osmotic pressure 
difference, taken at the wall for a permeate of pure solvent. With $\alpha=aJ$, the dimensionless 
pressure $P\equiv\Delta p\,v_0/k_BT$, and the dimensionless permeance $\kappa_p\equiv
aL_pk_BT/(v_0M_0)$, 
\begin{equation}\label{eq:closure} 
P=\Pi(\psi_a)+\frac{\mathcal{A}}{\kappa_p}.
\end{equation} 
This expression neglects the viscous pressure drop of the flow in the bath and any load carried 
by a solid network. The latter would add a cake resistance if the condensed layer were a gel rather than 
a liquid. Since Eq.~\eqref{eq:one_root_eq} relates the flux to the wall composition on both branches, the
flux and the pressure follow parametrically from $\psi_a$: 
\begin{equation}\label{eq:P_of_psia} 
\mathcal{A}(\psi_a)=\frac{G(\psi_a)-G(\psi_0)}{\ln
L},\qquad P(\psi_a)=\Pi(\psi_a)+\frac{\mathcal{A}(\psi_a)}{\kappa_p}. 
\end{equation} 
At a given flux, the condensed state has a much denser wall than the polarized state, and
hence a much larger $\Pi(\psi_a)$. This difference underlies the response to both an
imposed flux and an imposed pressure.

\subsubsection{Imposed flux} \label{sec:imposed_flux}

\begin{figure}[htbp] 
\centering 
\includegraphics[width=1\textwidth]{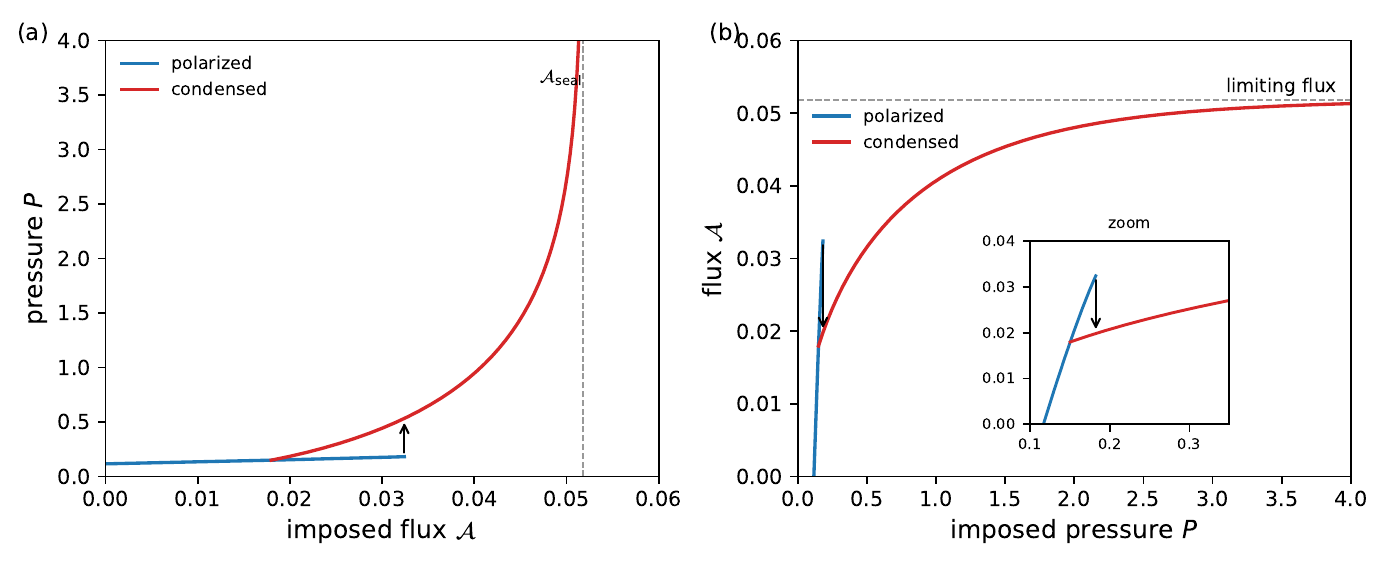}
\caption{Pressure response in the sharp-interface limit for example II ($\chi=2.3$,
$\psi_0=0.163$, $L=50$, $\kappa_p=1$), from Eq.~\eqref{eq:closure}. (a) Imposed flux. At
zero flux, $P=\Pi(\psi_0)$, the osmotic pressure of the feed. The polarized branch (blue)
ends at $\mathcal{A}=0.0324$, where the pressure jumps (arrow) from $0.18$ to $0.53$ onto
the condensed branch (red). The pressure diverges at sealing, $\mathcal{A}_{\rm
seal}=0.0518$. (b) Imposed pressure: the same branches, with the condensed flux saturating
at the limiting flux, $\mathcal{A}_{\rm seal}$. The inset shows the flux drop (arrow),
from $0.0324$ to $0.0198$, when the polarized branch ends at $P=0.18$.}
\label{fig:pressure} 
\end{figure}

Critical-flux measurements are usually made by imposing the flux and recording the
pressure. Figure~\ref{fig:pressure}(a) shows $P(\mathcal{A})$ for example II. First,
condensation appears as a jump of the pressure. For $\chi<\chi_\times$, the polarized state ends before sealing, and an upward flux sweep must
jump to the condensed state. In example II, the jump occurs at $\mathcal{A}=0.0324$: the
wall composition rises from $0.32$ to $0.91$, a layer extending to $R=5.7$ forms, and the
pressure roughly triples, from $0.18$ to $0.53$ for $\kappa_p=1$ (from $0.16$ to $0.51$
for $\kappa_p=3$). A downward sweep stays condensed down to the lower edge of the
condensed branch, so that the pressure--flux relation is hysteretic. For
$\chi>\chi_\times$, as in example I, sealing comes first, and an upward sweep beyond the
end of the polarized state has no steady state.

Second, sealing appears as a divergence of the pressure. Since $G'=f_b''(1-\psi)$ tends to unity
as $\psi\to1$, near sealing $G(1)-G(\psi_a)\simeq1-\psi_a$, and
Eqs.~\eqref{eq:one_root_eq} and \eqref{eq:A_seal} give $1-\psi_a\simeq(\mathcal{A}_{\rm
seal}-\mathcal{A})\ln L$. The osmotic pressure at the wall, Eq.~\eqref{eq:Posm}, then
diverges logarithmically, 
\begin{equation}\label{eq:approach} 
\Pi(\psi_a)\simeq-\ln\big[(\mathcal{A}_{\rm
seal}-\mathcal{A})\ln L\big]-\chi, 
\end{equation} 
and with it the pressure needed to impose the flux. Here, the jump and the hysteresis follow
from reversible bistability. Their relation to the hysteresis observed in filtration is
discussed in Sec.~\ref{sec:conclusions}.

\subsubsection{Imposed pressure and the limiting flux} \label{sec:fixed_pressure}

Figure~\ref{fig:pressure}(b) depicts $\mathcal{A}$ as a function of the imposed
pressure $P$ from Eq.~\eqref{eq:P_of_psia}. The derivative
$dP/d\psi_a=f_b''[\psi_a+(1-\psi_a)/(\kappa_p\ln L)]$ has the sign of $f_b''$, so that
$P(\psi_a)$ is not monotonic: the polarized branch ends at $P_b=P(\psi_s^-)$, where an
upward pressure sweep jumps to the condensed branch. Since the condensed state has the
larger osmotic pressure, the flux \emph{drops}: by about 40\% in example II and about 58\%
in example I. A downward sweep returns to the polarized branch at a lower pressure.

At high pressure, the flux saturates at the sealing flux, which is therefore the limiting
flux. Substituting $\Pi=P-\mathcal{A}/\kappa_p$ into Eq.~\eqref{eq:approach}, with
$\mathcal{A}$ replaced by $\mathcal{A}_{\rm seal}$ in the small term $\mathcal{A}/\kappa_p$,
gives $\mathcal{A}_{\rm seal}-\mathcal{A}\simeq
\exp\left(\mathcal{A}_{\rm seal}/\kappa_p-\chi-P\right)/\ln L$: the flux approaches the
sealing flux exponentially in the pressure.

Since $\Pi$ diverges as $\psi_a\to1$, the sealing flux is a true upper bound of the flux,
approached as the pressure diverges, and its value is given by the gel-polarization law of
Sec.~\ref{sec:sealing}, with the derived $c_g$. The relation to the osmotic-pressure model
of the limiting flux is discussed in Sec.~\ref{sec:conclusions}.

\subsection{Partial rejection, $\sigma<1$, and the flux gap} 
\label{sec:sigma_results}

We now return to $\sigma<1$, where the two branch equations remain coupled. Here, $G$
depends on the unknown permeate composition $\psi^*=(1-\sigma)\psi_a$, and the liquid
branch is shifted by the jump $[G]$, so that the single-curve picture of
Sec.~\ref{sec:graph_const} does not apply. The states follow instead from the explicit
solution of Sec.~\ref{sec:jump}.

\begin{figure}[htbp] \centering
\includegraphics[width=0.97\textwidth]{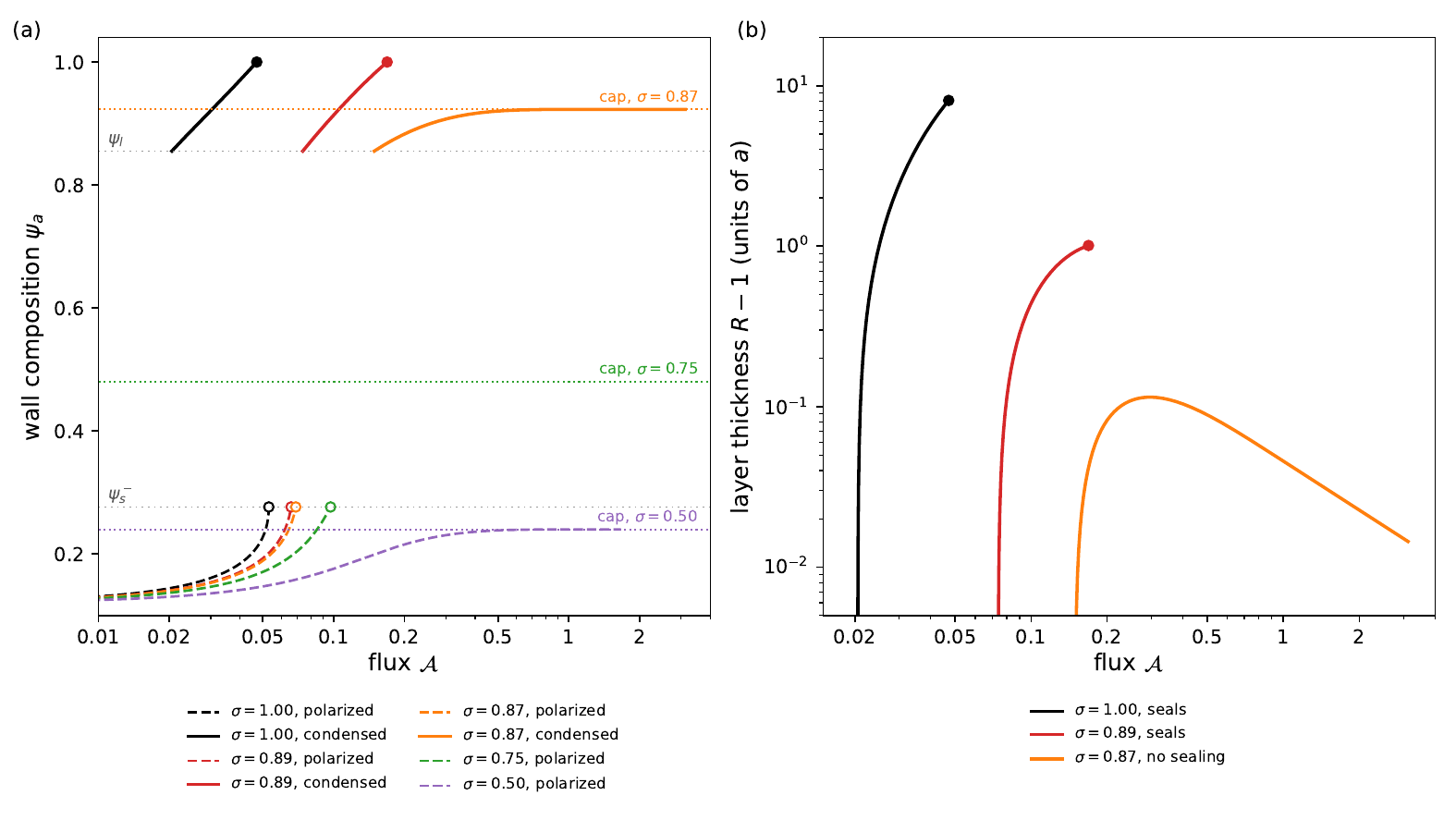} 
\caption{Partial
rejection in example I ($\chi=2.5$, $\psi_0=0.12$, $L=50$), from Eqs.~\eqref{eq:A_of_psia}
and \eqref{eq:R_of_psia}, with one $\sigma$ in each regime of Sec.~\ref{sec:sigma_results}
(same colors in both panels). (a) Wall composition against flux: polarized states
(dashed), ending at the gas spinodal (open circles), and condensed states (solid), ending
at sealing (filled circles). Dotted lines mark the caps $\psi_0/(1-\sigma)$, which the
wall can never exceed. For $\sigma=0.50$, the cap lies below $\psi_s^-$, and the polarized
state exists at every flux. For $\sigma=0.75$, the polarized state ends, but the cap lies
below $\psi_l$, and no condensed state exists. For $\sigma=0.87$ and $0.89$, the condensed
branch begins only above the end of the polarized branch, leaving a gap without steady
states; for $\sigma=0.87$, the cap lies below 1, and the layer never seals, whereas for
$\sigma=0.89$ the cap lies above 1, and the layer seals. For $\sigma=1$, the polarized and
condensed branches overlap in flux, which is the bistable window, and the polarized branch
extends beyond sealing, since $\sigma>\sigma_\times$. (b) The thickness of the condensed layer, $R-1$, 
on logarithmic axes. For $\sigma=0.87$, the layer thickens past the onset and then thins as 
$1/\mathcal{A}$, never
exceeding $0.11$, less than an interface width.} 
\label{fig:sigma} 
\end{figure}

\paragraph{The cap and thresholds} By the bound of Sec.~\ref{sec:bound}, the wall
composition cannot exceed the cap $\psi_0/(1-\sigma)$, whatever the flux; at large flux,
$\psi_a$ approaches the cap. As $\sigma$ decreases from unity, the cap descends and passes three 
special compositions: $\psi=1$, the liquid binodal $\psi_l$, and the gas spinodal $\psi_s^-$. This
defines three thresholds,
\begin{equation}\label{eq:sigma_thresholds} 
\sigma_1=1-\psi_0,\qquad
\sigma_l=1-\frac{\psi_0}{\psi_l},\qquad \sigma_s=1-\frac{\psi_0}{\psi_s^-}. 
\end{equation}
Below $\sigma_1$ there is no sealing, below $\sigma_l$ the wall cannot reach the liquid
branch, and below $\sigma_s$ it cannot even reach the gas spinodal. A fourth threshold,
$\sigma_g$, is where the end of the polarized branch (the wall at $\psi_s^-$) meets the
onset of the condensed branch (the front at the wall, $\psi_a=\psi_l$). For
$\sigma>\sigma_g$, the two branches overlap in flux, as for $\sigma=1$, whereas for
$\sigma<\sigma_g$ a range of fluxes separates them. In example I, $\sigma_s=0.566$,
$\sigma_l=0.860$, $\sigma_1=0.880$, and $\sigma_g=0.896$. A fifth threshold,
$\sigma_\times$, is where the sealing flux equals the flux at which the polarized state
ends, the analogue in $\sigma$ of $\chi_\times$ (Sec.~\ref{sec:sealing}). In example
I, $\sigma_\times=0.961$. The order of the thresholds depends on the parameters; in
example I, it gives six regimes, shown in Fig.~\ref{fig:sigma}(a) as plots of $\psi_a$
against $\mathcal{A}$.

Below $\sigma_s$ ($\sigma=0.50$ in the figure), the cap lies below the gas spinodal: the polarized state 
exists at every flux, with $\psi_a$ approaching the cap, and no condensation occurs. Between 
$\sigma_s$ and $\sigma_l$ ($\sigma=0.75$), the polarized state ends at a flux where $\psi_a$ reaches 
the gas spinodal, but the cap lies below $\psi_l$, so that no condensed state exists. Above that flux, 
\emph{no steady state exists}. Between $\sigma_l$ and $\sigma_g$, a condensed state exists, but only 
above the flux at which the polarized state ends, and in between lies a \emph{gap without steady 
states}. Above the gap, the condensed layer never seals if $\sigma<\sigma_1$ ($\sigma=0.87$), since 
the cap lies below 1, and it seals if $\sigma_1<\sigma<\sigma_g$ ($\sigma=0.89$). Between $\sigma_g$ 
and $\sigma_\times$, the two branches overlap in a bistable window, and the polarized state ends 
inside the condensed range, so that an upward sweep jumps to a condensed state. This is the ordering 
of example II at $\sigma=1$. None of the curves of Fig.~\ref{fig:sigma} lies in this narrow range. Above 
$\sigma_\times$, the bistable window remains, but the condensed state seals before the polarized state 
ends, as for $\sigma=1$ in the figure.

Figure~\ref{fig:sigma}(b) shows the thickness of the condensed layer as a function of the
flux for the three values of $\sigma$ at which condensation occurs.

\paragraph{There is no steady state in the gaps} The profiles increase monotonically
toward the wall: a condensed state requires $\psi_a\geq\psi_l$, and a polarized state
requires $\psi_a\leq\psi_s^-$. In a gap, neither is possible at that flux. The wall
reaches the spinodal and must demix, but a liquid layer cannot be sustained: it would
require a wall composition that the cap forbids (for $\sigma<\sigma_l$), or a flux larger
than the imposed one (in the gaps above $\sigma_l$). The behavior in the gaps requires the solution of the time-dependent problem.

\section{State diagrams} \label{sec:phase_lines}

We next construct state diagrams of this out-of-equilibrium system. Their regions are
labeled by the steady states that exist, and they are bounded by the lines at which a
branch of steady states begins or ends. There are four kinds of regions: (i) gas only
(polarized), where the polarized state is the only steady state; (ii) stable condensed,
where the condensed state, a liquid layer at the wall with the gas bath outside, is the
only steady state; (iii) both (bistable), where both exist and history selects one; and
(iv) no steady state.

\begin{figure}[htbp] \centering
\includegraphics[width=1\textwidth]{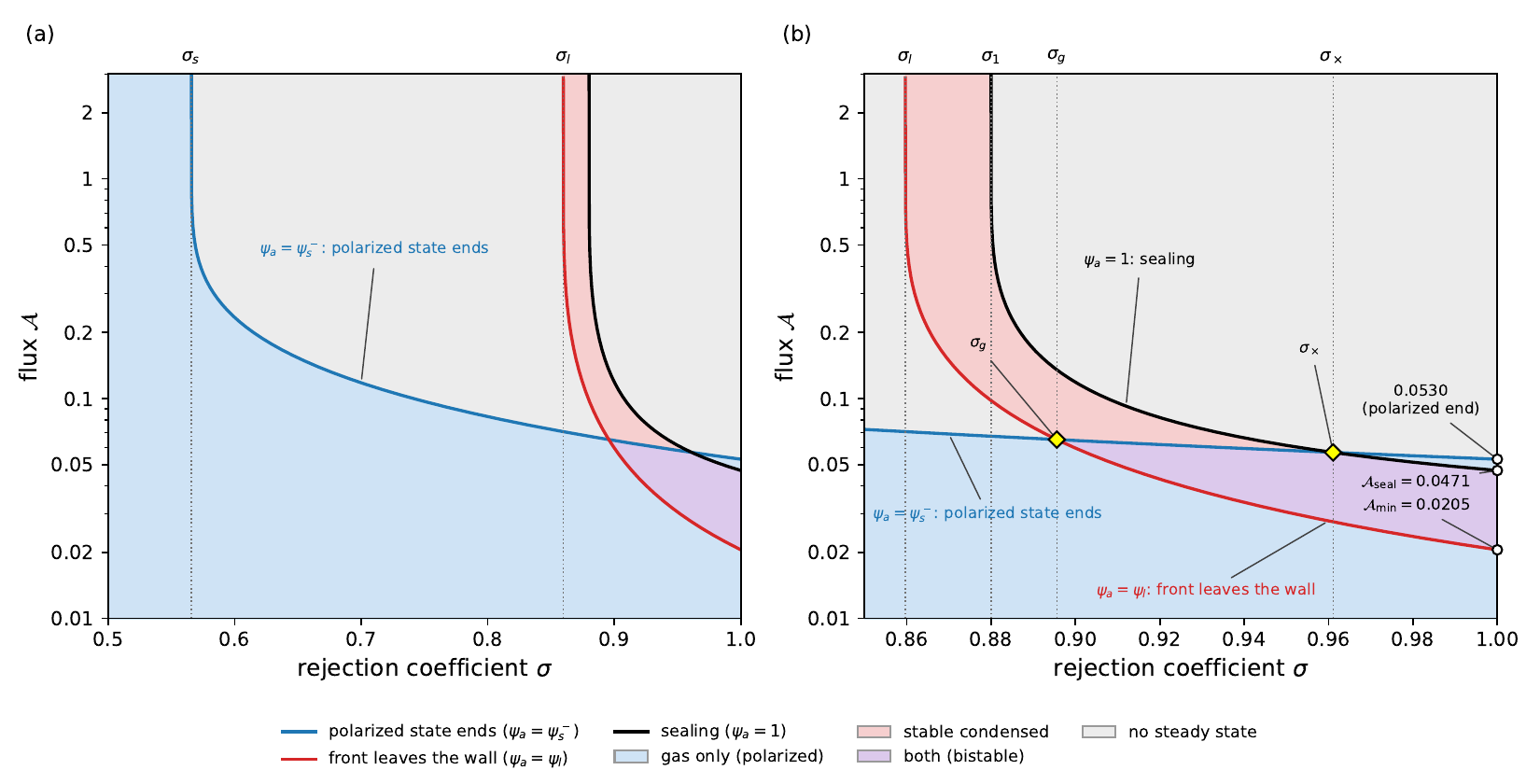} 
\caption{State diagram in the $(\sigma,\mathcal{A})$ plane in example I ($\chi=2.5$, $\psi_0=0.12$, 
$L=50$), in the sharp-interface limit. Colors mark which steady states exist, and lines mark where the wall
composition reaches the gas spinodal (blue; the polarized state ends), the liquid binodal
(red; the front leaves the wall, and the condensed state begins), and $\psi=1$ (black;
sealing). (a) The full range: the three lines diverge as $\sigma$ approaches $\sigma_s$,
$\sigma_l$, and $\sigma_1$, respectively. (b) Zoom on the range $0.85<\sigma<1$: the gap
without steady states between $\sigma_l$ and $\sigma_g$ below the $\psi_a=\psi_l$ line,
the bistable window above $\sigma_g$, and the crossing of the sealing line with the end of the 
polarized state at $\sigma_\times$. Diamonds mark the crossings $\sigma_g$ and $\sigma_\times$, and 
open circles at $\sigma=1$ the ladder of thresholds of Sec.~\ref{sec:graph_const}: $\mathcal{A}_{\min}$,
$\mathcal{A}_{\rm seal}$, and the end of the polarized state. The asymptotes $\sigma_s$,
$\sigma_l$, and $\sigma_1$ are given by Eq.~\eqref{eq:sigma_thresholds}. Above
$\sigma_\times$, a thin region between the black and blue lines is gas only: the polarized
state, metastable against sealing (Sec.~\ref{sec:sealing}).}
\label{fig:state_diagram} 
\end{figure}

\paragraph{The $(\sigma,\mathcal{A})$ diagram} Figure~\ref{fig:state_diagram} shows the
state diagram in the $(\sigma,\mathcal{A})$ plane, with the parameters of example I. Part
(b) is a zoom of part (a). It collects the six regimes of Sec.~\ref{sec:sigma_results}:
the lines of the existence thresholds diverge at $\sigma_s$, $\sigma_l$, and $\sigma_1$, the
gap without steady states lies between $\sigma_l$ and $\sigma_g$, the bistable window opens
above $\sigma_g$, and the sealing line crosses the end of the polarized state at
$\sigma_\times$.

\begin{figure}[htbp] 
\centering
\includegraphics[width=0.99\textwidth]{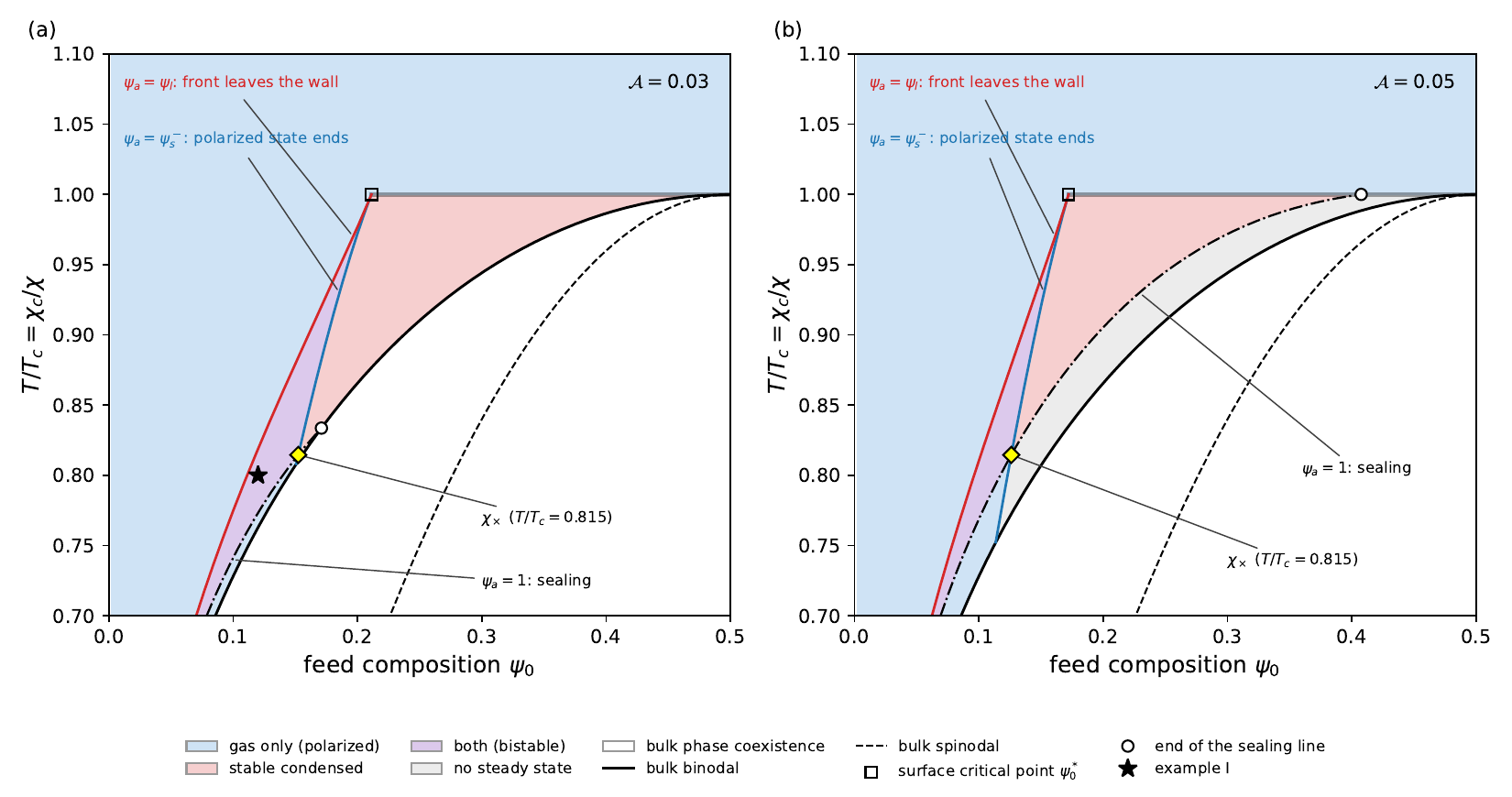} 
\caption{State diagram in the plane of feed composition and temperature for $\sigma=1$,
$L=50$, in the sharp-interface limit, at (a) $\mathcal{A}=0.03$ and (b)
$\mathcal{A}=0.05$. Colors mark which steady states exist, as in
Fig.~\ref{fig:state_diagram}. Feeds inside the bulk coexistence region (white) are
excluded. The existence lines are: the front leaves the wall
($\psi_a=\psi_l$, red), the polarized state ends ($\psi_a=\psi_s^-$, blue), and sealing
($\psi_a=1$, black, dash-dotted). The condensed states form a band on the gas side of the
bulk binodal (solid black line). The diamond marks the pinch point at
$T_\times/T_c=\chi_c/\chi_\times=0.815$, where the sealing line crosses the end of the polarized
state. Above $T_\times$, the bistable window separates the gas-only and stable-condensed regions.
Below $T_\times$, stable condensed states do not exist and the sealing line separates the bistable 
window from a thin band of polarized states, metastable against sealing, near the bulk binodal. 
The dashed line is the bulk spinodal. In (b), $\mathcal{A}$ is larger, feeds next to the binodal have 
sealed, and no steady state exists in the gray area. Open circles mark the end of the sealing line: on the 
binodal in (a), since $\mathcal{A}<\mathcal{A}^*$, and on $T=T_c$ in (b), since 
$\mathcal{A}>\mathcal{A}^*$ [Eq.~\eqref{eq:A_star}]. The star in (a) marks example I, in
the bistable window. Open squares mark the surface critical point, $\psi_0^*=0.211$ in (a)
and $0.172$ in (b). The gray line along $T=T_c$ is the second-order transition line. }
\label{fig:psi0_T} 
\end{figure}

\paragraph{The $(\psi_0,T)$ diagram} Figure~\ref{fig:psi0_T} shows the plane of feed
composition and temperature, $T/T_c=\chi_c/\chi$, at two fluxes and for $\sigma=1$. Above
$T_c$, only the polarized state exists. The condensed states occupy a band on the gas side
of the bulk binodal: feeds close to coexistence need only a small flux to condense. Along
a line of constant temperature, an increasing feed composition first enters the bistable
window, where the front leaves the wall. Above $T_\times$, the bistable window ends where the
polarized state ends, and a stable-condensed region follows. Below $T_\times$, the bistable
window ends at sealing, and a thin band of polarized states, metastable against sealing,
follows. The temperature $T_\times/T_c=\chi_c/\chi_\times=0.815$ is independent of the flux,
since $\chi_\times$ is set by $G(\psi_s^-)=G(1)$ alone. At the larger flux
[Fig.~\ref{fig:psi0_T}(b)], the feeds closest to the binodal have sealed, leaving a band
without steady states next to the binodal.

The sealing line ends where it meets the binodal or at the critical temperature $T=T_c$.
For a feed at coexistence, the onset flux $\mathcal{A}_{\rm min}$ vanishes, so that by
Eq.~\eqref{eq:seal_minus_min} its sealing flux is $[G(1)-G(\psi_l)]/\ln L$, which grows
with temperature, as coexistence weakens, up to 
\begin{equation}\label{eq:A_star} 
\mathcal{A}^*=\frac{G(1;\chi_c)-G(\tfrac12;\chi_c)}{\ln
L} \end{equation} 
at $T_c$, where $G(\psi;\chi)$ denotes $G$ at a given $\chi$. For $L=50$, $\mathcal{A}^*=0.0494$. For 
$\mathcal{A}<\mathcal{A}^*$, the sealing
line ends on the binodal, at $T/T_c=0.834$ for $\mathcal{A}=0.03$. For
$\mathcal{A}>\mathcal{A}^*$, the sealing line reaches $T=T_c$ at a feed below the critical
composition, $\psi_0=0.408$ for $\mathcal{A}=0.05$, on the horizontal second-order line. Only for
$\mathcal{A}=\mathcal{A}^*$ does it pass through the bulk critical point.

In the theory of Kroll and Tsori \cite{kroll_jcp2022} for systems under nonuniform forces, the
governing equation for profiles is $f_b'+h'q-\mu_0=0$, where $h(\psi)q(r)$ is the
generalized energy density of the external field. Here, each branch obeys
$G(\psi)={\rm const}+\mathcal{A}\ln(L/r)$, so that $G$ plays the role of their $f_b'$,
with $h(\psi)=-\psi\mathcal{A}\ln L$, linear in $\psi$, and $q(r)=\ln(L/r)/\ln L$. The
liquid branch is, in addition, shifted by $[G]$ for $\sigma<1$. The state diagrams are
therefore similar to theirs: the band of condensed states meets $T=T_c$ at the surface
critical point, $\psi_0^*$, from which a second-order line runs along $T=T_c$ to the bulk
critical point. The main difference is sealing, which has no counterpart there. Their
$f_b'$ is unbounded, so that any bias can be accommodated by the profile, whereas here $G$
remains finite at $\psi=1$, $G(1)=-\chi$, because the mobility $m=\psi(1-\psi)$ vanishes
there and enters through $f_b''m/\psi$. A flux larger than the sealing flux would require
$\psi_a>1$: physically, a nearly pure dense layer cannot carry the solvent flux, because
its mobility vanishes. Sealing also limits how close to the binodal the condensed states
reach: below the temperature at which the sealing line meets the binodal, and at every
temperature for $\mathcal{A}>\mathcal{A}^*$, feeds close to the binodal have sealed.

\section{Finite interface width} \label{sec:numerics}

The sharp-interface limit of Secs.~\ref{sec:large_scale}--\ref{sec:phase_lines} treats the
front as a step at which $\mu=\mu_{\rm coex}$, and a condensed layer as a region of bulk
liquid. This picture fails when the width of the interface, of the order of the
correlation length $\xi=\sqrt{\veps/f_b''}$, becomes comparable to the thickness of the
condensed layer, $R-1$, as may occur for thin layers, small systems, or near $T_c$. To test the
sharp-interface results, we solve the full steady equations, Eqs.~\eqref{eq:mu} and
\eqref{eq:caseB}, as a system of three first-order equations. The front position $R$ is defined as the
outermost radius at which $\psi=1/2$. The numerical method, its accuracy, the full
profiles, partial rejection, and the corrected state diagram are given in the
SM. The results are summarized here.

\begin{figure}[htbp]
\centering
\includegraphics[width=1\textwidth]{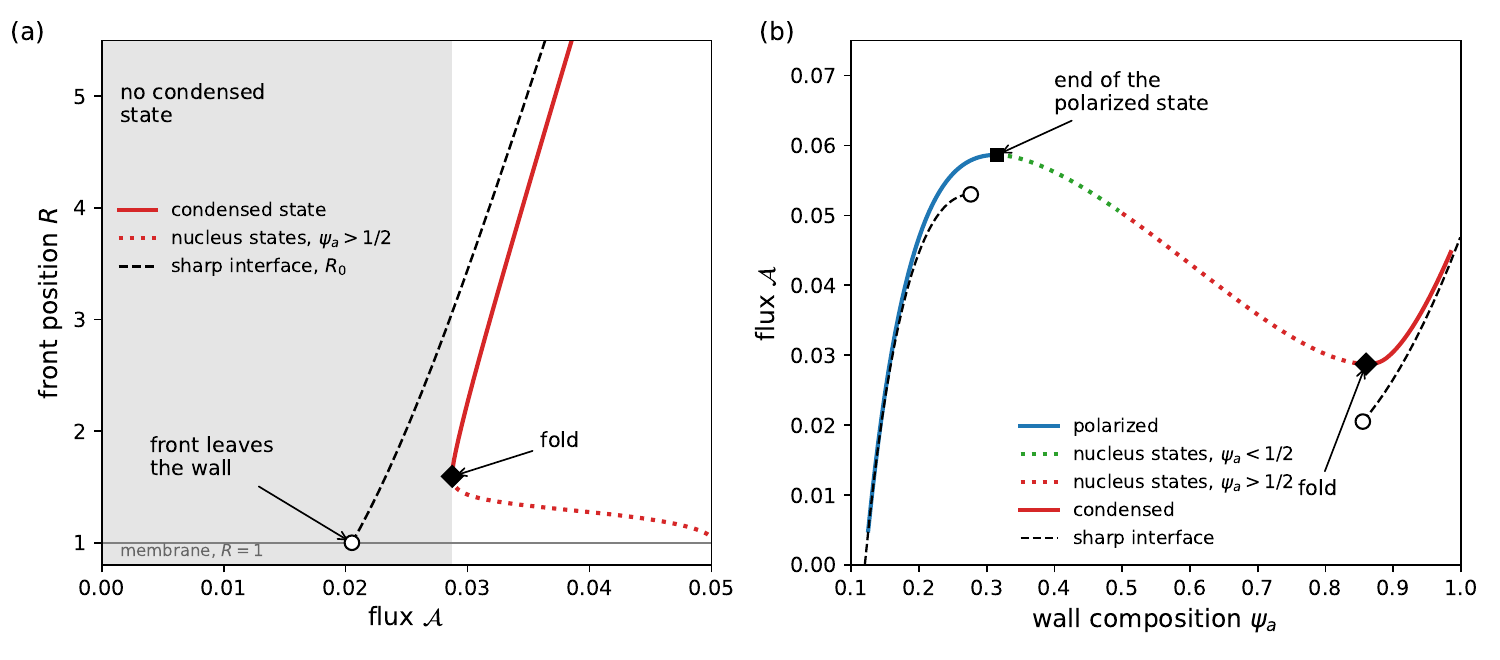}
\caption{The fold of the condensed branch in example I ($\chi=2.5$, $\psi_0=0.12$,
$\sigma=1$, $\veps=0.05$, $L=50$). (a) Front position $R$, the outermost radius at which
$\psi=1/2$, against the flux $\mathcal{A}$. Solid: condensed states; dotted: nucleus states. With 
decreasing $\mathcal{A}$, 
the sharp-interface front $R_0$, Eq.~\eqref{eq:R0} (dashed), reaches the membrane where the
front leaves the wall (open circle, $\mathcal{A}_{\min}=0.0205$). The full condensed branch
turns back at the fold (diamond, $\mathcal{A}=0.0287$, $R=1.59$). At higher fluxes, a
condensed state and a nucleus both exist. Below the fold (shaded), no state with a front
exists. (b) Flux against wall composition along the whole branch: polarized states (blue),
nucleus states (dotted), and condensed states (red, solid). Nuclei with $\psi_a>1/2$ (red, dotted)
form the dotted curve of (a). Nuclei with $\psi_a<1/2$ (green) have no point at which $\psi=1/2$, hence 
no front, and do not appear in (a). Filled symbols mark the
turning points of the full branch: the end of the polarized state (square), a maximum of
$\mathcal{A}$, and the fold (diamond), a minimum. Dashed: the sharp-interface branches from
Eq.~\eqref{eq:P_of_psia}. Open circles mark their ends: the end of the polarized state at
the gas spinodal, $\psi_a=\psi_s^-$, and the onset of the condensed state at the liquid
binodal, $\psi_a=\psi_l$. No sharp-interface state has a wall composition between them.}
\label{fig:numerics_fold}
\end{figure}

\paragraph{The fold} A ``fold'', or turning point, is a point at which a branch of
steady states, followed as a control parameter varies, turns back on itself. On one side
of the fold, two steady states exist. They approach each other as the parameter
approaches the fold, merge there, and disappear beyond it. Figure~\ref{fig:numerics_fold}(a)
shows this behavior for the front position $R$ against the flux $\mathcal{A}$. As $\mathcal{A}$
decreases, the sharp-interface front (dashed) moves inward and ends when it reaches the 
membrane ($R=1$) at the onset flux, $\mathcal{A}_{\min}=0.0205$ in example I. The full condensed 
front, on the other hand, turns back at the fold, at $\mathcal{A}=0.0287$ and $R=1.59$ (diamond), 
where the layer is still a few interface widths thick. Above the fold flux, a condensed state (solid line)
and a nucleus (dotted) both exist. Below it, no condensed state exists.

Figure~\ref{fig:numerics_fold}(b) shows the full $\mathcal{A}(\psi_a)$ branch, where the
flux rises along the polarized states to a maximum at the end of the polarized state, falls
through a sequence of intermediate states (dotted) to a minimum, the fold, and rises again
along the condensed states up to sealing. The intermediate states are thin films at the
wall, too thin to persist. We call them nucleus states: they sit on the barrier between the
polarized and condensed states, and mediate the switch between them
(Sec.~\ref{sec:graph_const}). In the sharp-interface limit, by contrast, wall compositions between the 
gas spinodal $\psi_s^-$ and the liquid binodal $\psi_l$ are not possible in steady state, and the black 
dashed curve is discontinuous.

Table~\ref{tab:numerics} compares the thresholds for the onset of the condensed state and
for the end of the polarized one. Both rise, for different reasons. Because of surface
tension, a thin layer bounded by a curved interface needs a higher chemical potential to
persist, as in the Gibbs--Thomson effect of nucleation. A thin layer also ``feels'' the
wall, and the condensed branch therefore ends at a finite thickness, 13--40\% above the
sharp-interface onset in the cases computed. The polarized state, on the other hand,
survives beyond the spinodal. In Cahn--Hilliard theory, a perturbation of a uniform mixture
inside the spinodal grows only if its wavenumber is smaller than $k_c=\sqrt{|f_b''|/\veps}$,
whereas the steady wall layer varies on exactly this scale. The layer is therefore marginal,
and the end of the polarized state rises by 10--13\%. As a result, the bistable window is
narrower than in the sharp-interface limit and lies at higher fluxes.

The condensed fronts themselves lie about one fiber radius
closer to the wall than the sharp-interface front, mainly because of the Gibbs--Thomson
shift, whereas the polarized profiles are virtually unchanged (SM, Fig.~S2). Under an
imposed flux, the jump of the pressure in example II moves to $\mathcal{A}=0.0365$, and the pressure
rises by a factor of $3.6$ rather than about three (SM, Sec.~S3). For partial rejection, the
corrections have the same character, and the bistable window shrinks as $\sigma$ decreases
toward $\sigma_l$, as in the sharp-interface limit (SM, Table~S1).

\begin{table}[htbp]
\centering
\begin{tabular}{lcccc}
\toprule
& \multicolumn{2}{c}{onset of the condensed state} & \multicolumn{2}{c}{end of the polarized state}\\
case & sharp interface & numerics (fold) & sharp interface & numerics\\
\midrule
I ($\chi=2.5$, $\psi_0=0.12$) & $0.0205$ & $0.0287$, $R=1.59$ & $0.0530$ & $0.0586$\\
II ($\chi=2.3$, $\psi_0=0.163$) & $0.0180$ & $0.0237$, $R=1.68$ & $0.0324$ & $0.0365$\\
$\chi=2.2$, $\psi_0=0.10$ & $0.0948$ & $0.1070$, $R=1.49$ & $0.1023$ & $0.1125$\\
\bottomrule
\end{tabular}
\caption{Onset of the condensed state and end of the polarized state, as fluxes
$\mathcal{A}$, for $\sigma=1$: sharp-interface limit and full numerical solutions
($\veps=0.05$, $L=50$). In the sharp-interface limit, the onset is the flux at which the
front leaves the wall, $\psi_a=\psi_l$, and the polarized state ends at
$\psi_a=\psi_s^-$. In the full solutions, the onset is the fold, and $R$ is the front
position there.}
\label{tab:numerics}
\end{table}

Redrawn with the full numerics, the state diagram of Fig.~\ref{fig:psi0_T} keeps its
structure, but the fold and the end of the polarized state move toward the binodal and
meet at a cusp, between $T/T_c=0.97$ and $0.98$ (SM, Fig.~S3). The bistable window thus
closes below $T_c$. An analogous effect ends capillary condensation in a pore: a
gas-filled and a liquid-filled pore coexist with hysteresis, and the hysteresis disappears
below the bulk $T_c$ when the correlation length becomes comparable to the pore width
\cite{evans_jcp1986,evans_jpcm1990}. Here, the length that
competes with the correlation length is not a fixed width but the thickness of the
condensed layer at the fold, between the membrane and the front. The sealing line 
in Fig.~\ref{fig:psi0_T} barely moves, since layers near sealing are many interface widths thick.

The sharp-interface results are therefore robust. At $\veps=0.05$, where the interface is about half as 
wide as the fiber radius, the finite width raises the onset of the condensed state by 13--40\%, the end of 
the polarized state by 10--13\%, and the sealing flux by about 1\%: the thinner the condensed layer at a 
threshold, the larger the shift. At the interface widths of real systems, about a thousand times smaller 
relative to the fiber, the corrections are negligible except very close to $T_c$ 
(Sec.~\ref{sec:experiments}).

\section{Experimental realizations}\label{sec:experiments}

We now examine the applicability of the theory to experiments. The permeate flux at the fiber surface is $J=\mathcal{A}D/a$, where $D$ is the diffusivity
of the retained component in the dilute limit. Every threshold of
Sec.~\ref{sec:graph_const} has the form $\mathcal{A}_X\ln L=G(X)-G(\psi_0)\equiv\Delta
G_X$, so that 
\begin{equation}\label{eq:J_threshold} 
J_X=k\,\Delta G_X,\qquad k\equiv\frac{D}{a\ln L}.
\end{equation} 
Here, $k$ is the mass-transfer coefficient of membrane science. The thickness of the condensed 
layer is $h=(R_0-1)\,a$, with $R_0$ from Eq.~\eqref{eq:R0}. When the polarization layer, of thickness $\delta=(L-1)a$, is thin compared with the fiber
radius, the geometry is nearly planar: $\ln L\simeq\delta/a$, and $k\simeq D/\delta$, the
film-model value, as in the gel-polarization law of Sec.~\ref{sec:sealing}. In this limit, the onset flux of the condensed state, 
$J_{\rm on}=k\,\Delta G_{\rm 
on}$ with $\Delta G_{\rm on}=G(\psi_g)-G(\psi_0)$, and the sealing flux, $J_{\rm seal}=k\,\Delta G_{\rm 
seal}$ with $\Delta G_{\rm seal}=G(1)-G(\psi_0)$, fix the thickness of the condensed layer at sealing, 
$h=\delta\,(1-\Delta G_{\rm on}/\Delta G_{\rm seal})$. Pressures are converted to physical values by 
multiplying the dimensionless pressures by $k_BT/v_0$, where $v_0$ is the volume of a lattice site.

%\paragraph{A candidate system}
Solutions of the $\gamma$-crystallins, proteins of the eye lens, are the classic protein
solutions with a liquid--liquid coexistence. For four bovine $\gamma$-crystallins, Broide
\emph{et al.}~\cite{benedek_pnas1991} measured coexistence curves with critical temperatures of about
$5^\circ$C ($\gamma$-II and $\gamma$-IIIb) and about $38^\circ$C ($\gamma$-IIIa and
$\gamma$-IVa), all with nearly the same critical concentration, $C_c=289\pm20$~mg/mL, and
the same binodal shape, 
\begin{equation}\label{eq:crystallin_binodal}
\frac{|C-C_c|}{C_c}=A\left(\frac{T_c-T}{T_c}\right)^{\beta},\qquad A=2.6,\quad\beta=0.325.
\end{equation} 
Both critical temperatures are accessible, and the measured coexistence curve is described
by a form symmetric about $C_c$, like the binodal of Eq.~\eqref{eq:binodal}. The proteins have a
molecular weight of about $20$~kDa, a partial specific volume of about $0.71$~mL/g, and a
hydrodynamic radius of about $2.4$~nm, giving $D\simeq 1.2\times10^{-10}$~m$^2$/s at
$32^\circ$C. A protein of this size is fully retained by an ultrafiltration membrane with
a cut-off of a few kDa, so that $\sigma\simeq1$.

The symmetric Flory--Huggins free energy does not reproduce
Eq.~\eqref{eq:crystallin_binodal} as a function of temperature because the measured binodal is
much flatter near $T_c$. We therefore map the model onto the experiment by composition using
$C/C_c=\psi/\psi_c$ with $\psi_c=1/2$. A
model state with binodal $\psi_g$ and feed $\psi_0$ corresponds to the temperature at
which the dilute branch of Eq.~\eqref{eq:crystallin_binodal} lies at $C_g=2C_c\psi_g$, and
to the feed $C_0=2C_c\psi_0$. The lattice site is chosen so that the number densities
agree, $v_0=(1/2)v_m/\phi_c$, where $v_m$ is the volume of one protein and
$\phi_c\simeq0.21$ the critical volume fraction, yielding
$k_BT/v_0\simeq 0.7$~bar. Example I then corresponds to a feed
$C_0\simeq 69$~mg/mL at $5.7$~K below $T_c$, where $C_g\simeq 84$~mg/mL, and example II to
$C_0\simeq 94$~mg/mL at $3.3$~K below $T_c$, where $C_g\simeq 118$~mg/mL. Liquid--liquid
coexistence in these solutions is reported to be metastable with respect to crystallization
\cite{benedek_pnas1992}, so experiment must rely on crystallization being sufficiently slow.

We propose two realizations, both with an ultrafiltration membrane with a cut-off of a few
kDa, in different geometries. The first is a flat membrane in a stirred cell, or a crossflow
module, in which stirring sets $\delta\simeq10$--$100~\mu$m and hence
$k=D/\delta\simeq4$--$40$~L\,m$^{-2}$\,h$^{-1}$ (LMH). This is the planar limit, and
Eq.~\eqref{eq:J_threshold} reduces to the film model. The second realization tests the
radial geometry. A single hollow-fiber membrane of outer radius $a=0.1$~mm sits on the
axis of a cylindrical chamber of radius $0.5$~mm, whose outer wall is a coarse screen
behind which the feed is stirred. The screen holds a composition $\psi_0$ at $L=5$, and the chamber
itself is unstirred. Then $k=D/(a\ln L)\simeq2.7$~LMH. The thresholds follow from
Eq.~\eqref{eq:J_threshold}. In the radial chamber, the condensed layer at sealing extends
to $R_0=L^{1-\Delta G_{\rm on}/\Delta G_{\rm seal}}$, from Eq.~\eqref{eq:R0}. The flux
thresholds for the two cases are given in the top and bottom parts of Table \ref{tab:estimates}.

\begin{table}[htbp] 
\centering 
\begin{tabular}{lcc} 
\toprule & example I & example II\\
\midrule feed $C_0$; temperature below $T_c$ & $69$~mg/mL; $5.7$~K & $94$~mg/mL; $3.3$~K\\
$\Delta G$: onset, sealing, end of the polarized state & $0.080$, $0.184$, $0.207$ &
$0.070$, $0.203$, $0.127$\\ 
\midrule \multicolumn{3}{l}{\emph{Stirred cell}, $\delta=10$--$100~\mu$m}\\ onset flux (LMH) & $0.35$--$3.5$ & $0.30$--$3.0$\\ sealing flux
(LMH) & $0.8$--$8.0$ & $0.9$--$8.8$\\ end of the polarized state (LMH) & $0.9$--$9.0$ &
$0.55$--$5.5$\\ condensed layer at sealing & $6$--$57~\mu$m & $7$--$66~\mu$m\\ 
\midrule
\multicolumn{3}{l}{\emph{Radial chamber}, $a=0.1$~mm, $L=5$}\\ onset flux (LMH) & $0.22$ &
$0.19$\\ sealing flux (LMH) & $0.50$ & $0.55$\\ end of the polarized state (LMH) & $0.56$
& $0.34$\\ condensed layer at sealing, $h=(R_0-1)a$ & $150~\mu$m & $190~\mu$m\\ 
\midrule jump of the
transmembrane pressure & --- & $0.25$~bar\\ 
\bottomrule \end{tabular} 
\caption{Physical thresholds for $\gamma$-crystallin solutions mapped onto examples I and II, in the
sharp-interface limit. The ranges in the stirred-cell part of the table correspond to the
range of $\delta$. Example I lies above $\chi_\times$, and its polarized state ends above
the sealing flux, so that an upward sweep leads directly to sealing, without a jump to a finite pressure. We used 
$D=1.2\times10^{-10}$~m$^2$/s and $k_BT/v_0=0.7$~bar.}
\label{tab:estimates} 
\end{table}

%\paragraph{Temperature as a control parameter}

Since the feed lies close to the binodal, small changes of temperature change the thresholds 
substantially. In example I, the feed, $C_0\simeq69$~mg/mL at $5.7$~K below $T_c$, lies only 
$15$~mg/mL below the dilute branch, and a change of $1$~K alters the distance of the feed from the 
binodal by almost $100\%$. In the mapped model, cooling by $1$~K lowers $\Delta G_{\rm on}$ from 
$0.080$ to $0.021$ and $\Delta G_{\rm seal}$ from $0.184$ to $0.114$, whereas warming by $0.5$~K  
raises the dilute branch of the binodal from $84$ to $90$~mg/mL. This brings the system to 
$\chi_\times$, where the end of the polarized state and sealing coincide. A temperature range of about 
$1$~K thus sweeps a fixed feed across the whole state diagram of Fig.~\ref{fig:psi0_T}, and the 
temperature must be controlled to about $0.1$~K. The same sensitivity offers a second experimental 
route: keep the flux fixed and vary the temperature.

%\paragraph{The measurement}
In either geometry, the flux can be imposed by withdrawing the permeate with a syringe
pump at a set rate, while a transducer records the transmembrane pressure. At the small
fluxes of the radial chamber, this is the natural choice. A fiber $10$~cm long has an area
of $6\times10^{-5}$~m$^2$, so that $0.5$~LMH corresponds to about $30~\mu$L/h. The flux is
raised in steps and then lowered, and each step is held for longer than the diffusion time
across the chamber, $(0.4~{\rm mm})^2/D\simeq20$~min. In the stirred cell, the
corresponding time $\delta^2/D$ varies from $1$~s to $1.5$~min.

For example II, the prediction is a jump of the transmembrane pressure, by about
$0.25$~bar, at the end of the polarized state, and a return to the low-pressure branch at
a lower flux on the way down, as in the hysteresis loop of Fig.~\ref{fig:pressure}. In units
of $k_BT/v_0$, the pressure jumps from $0.18$ to $0.53$ (Sec.~\ref{sec:imposed_flux}). The
jump comes entirely from the wall osmotic pressure, since the permeance term of
Eq.~\eqref{eq:closure}, $J/L_p$ in physical units, is the same on both sides of the jump
and only adds a smooth background. For a
membrane permeance $L_p\gtrsim10$~LMH/bar and fluxes below $1$~LMH, this background is
below $0.1$~bar, so that the jump stands out clearly. At imposed pressure, the flux should
instead saturate at the sealing flux. Two signatures would distinguish this mechanism from
ordinary fouling or gel formation: the loop is reversible and reproducible, and its edges
move with temperature as the binodal does.

Elastin-like polypeptides offer an alternative system. They undergo a liquid--liquid
separation upon heating, with a transition temperature that can be tuned by sequence,
chain length, and salt. They are produced recombinantly in large amounts, and their phase
transition is already used with membranes, to retain aggregates of an elastin-like fusion
protein by microfiltration \cite{carlos_biobio2006}. In that work, a condensation
transition is induced in the bulk feed, and a microfiltration membrane retains the
resulting droplets. Here, an ultrafiltration membrane would retain the individual chains of a one-phase feed, and the condensation would be produced at the
membrane by the driving flux itself. The coexistence curves of these polypeptides are
strongly asymmetric, with a very dilute lower branch, so that the symmetric model is a
poorer guide to them than to the $\gamma$-crystallins. In addition, with a lower critical
solution temperature, warming, rather than cooling, brings the feed toward coexistence.

Two conclusions follow. First, all thresholds lie at low fluxes, between a fraction of an
LMH and a few LMH, well below the tens of LMH typical of ultrafiltration: a feed close to
its binodal condenses and seals at modest fluxes, and the bistable window requires low
fluxes or strong stirring. Second, real interfaces are narrow compared with the fiber. In
the mean-field model, the interface between coexisting phases has the width
$w\simeq\sqrt{B}\,t^{-1/2}$, where $t=(T_c-T)/T_c$, diverging at $T_c$. With
$\sqrt{B}\simeq v_0^{1/3}\simeq4$~nm, $a=0.1$~mm, and $t\simeq0.01$, at the closest
approach to $T_c$ considered here, $w/a\simeq4\times10^{-4}$. In the numerics of
Sec.~\ref{sec:numerics}, by contrast, $\sqrt{\veps}=0.22$ and $t=0.2$ in example I, so
that $w/a\simeq0.5$. The corrections beyond the sharp-interface limit scale with $w/a$, so
that they are about a thousand times smaller in the experiment than in the numerics: the
Gibbs--Thomson shift of the front, about one fiber radius in the numerics, falls to about
$0.1~\mu$m. Except within a small fraction of a kelvin of $T_c$, the sharp-interface
results are the relevant ones in practice.

\section{Discussion and conclusions} \label{sec:conclusions}

We have studied the steady states of a binary mixture drawn radially toward a membrane
that rejects one of its components. The key relations and figures are the graphical construction of the 
steady states [Eq.~\eqref{eq:one_root_eq} and Fig.~\ref{fig:G_levels}], the sealing flux 
[Eq.~\eqref{eq:A_seal_sym}], the pressure response [Eq.~\eqref{eq:closure} and
Fig.~\ref{fig:pressure}], the threshold rejections [Eq.~\eqref{eq:sigma_thresholds}], the physical 
threshold fluxes [Eq.~\eqref{eq:J_threshold} and Table~\ref{tab:estimates}], and the state diagrams of 
Figs.~\ref{fig:state_diagram} and~\ref{fig:psi0_T}.

The mixture can separate into two liquid phases, but the feed is in the stable dilute
(gas) phase. In the sharp-interface limit, the composition follows from algebraic
relations, Eq.~\eqref{eq:G_relation} on each branch, and the steady states fall into two
families: a polarized state, in which the rejected component accumulates smoothly toward
the membrane, and a condensed state, in which a layer of the dense phase covers the
membrane, bounded by a front at bulk coexistence.

Four results follow. The first is bistability with hysteresis. Over a window of fluxes,
both states exist. The window opens where the front of the condensed state leaves the wall, at
the binodal, and closes where the wall of the polarized state reaches the spinodal
(Sec.~\ref{sec:graph_const}). A sweep of the flux therefore traces a hysteresis loop that
requires no irreversibility: on the way down, the dense layer redissolves completely.
The second concerns sealing and the limiting flux. As the flux rises, the condensed layer grows
until it seals the membrane, and beyond the sealing flux no steady state exists. At an
imposed pressure, the flux saturates at the sealing flux, which is therefore the limiting
flux. Its dependence on the feed generalizes the gel-polarization law
(Sec.~\ref{sec:sealing}).

The third is a pressure signature. Under an imposed flux, the transition from the polarized to
the condensed state appears as a jump of the transmembrane pressure, by a factor of about
three in example II, which comes entirely from the wall osmotic pressure
(Sec.~\ref{sec:imposed_flux}). The fourth concerns partial rejection. For $\sigma<1$, the enrichment
at the wall is capped at $1/(1-\sigma)$, for any free energy and mobility, and a condensed
layer requires $\sigma>\sigma_l=1-\psi_0/\psi_l$, whatever the flux. Close to $\sigma_l$,
ranges of flux appear in which no steady state exists (Sec.~\ref{sec:sigma_results}).

Full numerical solutions at a finite interface width confirm these results
(Sec.~\ref{sec:numerics}). The onset of the condensed state becomes a fold, at a layer a
few interface widths thick, and the bistable window narrows and moves to higher fluxes.
Near $T_c$, it closes. For real interfaces, which are about a thousand times narrower 
than in the numerics, relative to the fiber, these corrections are negligible. For
solutions of $\gamma$-crystallin a few kelvins below their critical temperature, the
thresholds lie between a fraction of an LMH and a few LMH, and the pressure jump is about
$0.25$~bar, within reach of a constant-flux experiment (Sec.~\ref{sec:experiments}).

Two criteria for the onset of fouling coexist in the membrane literature. Bacchin and
co-workers place it where the wall reaches the maximum of the osmotic pressure, i.e., the
spinodal, beyond which the accumulated matter forms an irreversible condensed phase
\cite{bacchin_ces2002,bacchin_desal2005}. Their zero-flux balance integrates
to the planar analogue of Eq.~\eqref{eq:G_relation}. Park, Dhont, and N\"agele \cite{park_jcp2026}, for
hard spheres in a hollow fiber, describe cake formation when the wall reaches the freezing fraction,
the fluid branch of fluid--solid coexistence. Here the two criteria are the two edges of
the bistable window, and each is right for one direction of a sweep: a rising flux keeps
the polarized state up to the spinodal criterion, and a falling flux keeps the condensed
layer down to the binodal criterion, or, at a finite interface width, down to the fold.

Metastability and hysteresis have been attributed to irreversibility in filtration. Chen
\emph{et al.}~\cite{chen_jms1997} imposed the flux and found a stable pressure below the critical flux
and an unstable, hysteretic one above it, which they attributed to a consolidated cake.
Sim \emph{et al.}~\cite{sim_jms2014} describe a fouling layer driven metastable by polarization,
whose transition to a dense gel is delayed by the kinetics of aggregation. Mondal \emph{et
al.}~\cite{mondal_jfe2020} attribute a hysteretic relation between flux and pressure to the
consolidation and growth of a gel layer. In the present theory, hysteresis follows from
reversible bistability. For colloids, the condensed phase is often genuinely irreversible,
so that the mechanism is most relevant to protein and polymer solutions near a
liquid--liquid phase separation, where it predicts hysteresis even when the dense layer
redissolves completely.

The osmotic-pressure model of flux limitation \cite{wijmans_jms1984} is now the
standard alternative to the gel-polarization model: with a virial osmotic pressure and a
mass-transfer coefficient corrected for viscosity, it reproduces the plateau of the flux
and its logarithmic dependence on the feed without postulating a gel layer
\cite{field_memb2022,binabaji_jms2015}. Because a virial osmotic pressure stays
finite, however, the flux keeps rising slowly with the pressure, as the cube root of the
pressure according to Denisov \cite{denisov_jms1994}, and, as Wijmans \emph{et al.}\ note,
the model does not predict a fully limiting flux. Colloidal models whose osmotic pressure diverges at close
packing do predict one \cite{bacchin_ces2002,park_jcp2026}, but
without a reversible coexistence of liquid phases. The present theory joins the two pictures. The
polarized state is the osmotic-pressure model with a Flory--Huggins osmotic pressure. Near
a liquid--liquid phase separation, the same free energy also produces a condensed layer,
which plays the role of the gel layer of the gel-polarization model, but follows from the
phase diagram instead of being postulated. Since $\Pi$ diverges as the wall approaches the
pure dense phase, the flux at a fixed pressure has a true upper bound, the sealing flux.
Furthermore, below $T_c$, $\Pi$ has a loop that adds jumps and hysteresis
(Sec.~\ref{sec:fixed_pressure}). Wijmans \emph{et al.}\ also asked what the concentration
at which the extrapolated flux vanishes represents: one whose osmotic pressure equals the
applied pressure, or a gel concentration. Here it is neither: it is the solubility of the
rejected component relative to its pure dense phase, $c_g=e^{-\chi}$ for equal molecular
sizes (Sec.~\ref{sec:sealing}). Karode \cite{karode_jms2000} identified the gel concentration with the dense branch 
of the binodal. In the present theory, the condensed layer on the membrane is indeed this phase: 
its composition is $\psi_l$ at the front, and at the wall when the layer first forms, and rises toward 
the wall as the layer thickens. The constant in the flux law, however, is a different quantity.

Condensation near gas production wells, known as condensate banking, follows the same
logarithmic radial profile \cite{whitson_spe1996}. There, however, the liquid forms
because the pressure falls below the dew point, not because a rejected component
accumulates.

Microfluidic pervaporation is the planar counterpart of the present problem, and Schindler
and Ajdari \cite{schindler_epje2009} treat it with the same ingredients as
Secs.~\ref{sec:large_scale}--\ref{sec:phase_lines}: local equilibrium, and sharp interfaces
whose compositions follow from bulk coexistence. In a dead-ended channel, however, the
densest phase keeps growing, whereas an open bath and a rejecting membrane allow stationary
fronts, and with them bistability, hysteresis, and sealing. Devices whose channel opens
onto a reservoir would be a natural test bed for the present predictions.

The bistable window rests on the assumption that the dilute phase at the wall stays
metastable, without nucleation, up to the spinodal. Heterogeneous nucleation on the
membrane surface would lower the upper edge of the window, and with it the flux at which
the pressure jumps. The lower edge, set by the dissolution of the condensed layer, would
not move. The free energy used here is the symmetric Flory--Huggins form, adequate for
solutions with a nearly symmetric coexistence curve, such as the $\gamma$-crystallins. A
quantitative prediction for most macromolecular solutions, whose binodals are asymmetric,
requires a free energy fitted to the system. Stability in two dimensions is a separate question.
Where a layer thickens, the wall osmotic pressure rises and the local flux falls, which
suggests that a uniform ring is stable against modulations of its thickness; this remains
to be tested.
Finally, the predictions call for experiments: constant-flux, outside-in filtration of a protein or
polymer solution near its liquid--liquid phase separation, which should show a jump of the
transmembrane pressure and a reversible hysteresis loop that moves with temperature.

%% ===================== End matter (complete before submission) =====================
%% Order required by the journal: these statements, then the acknowledgements,
%% before the appendices and the references.

%\section*{Declaration of competing interest} The author declares that he has no
%known competing financial interests or personal relationships that could have appeared to
%influence the work reported in this paper. 
%
%\section*{CRediT authorship contribution statement} Yoav Tsori:
%Conceptualization, Methodology, Formal analysis, Software, Writing -- original draft,
%Writing -- review and editing.
%
%\section*{Data availability} The Python scripts that produce all results and figures of
%this paper and of the Supplementary Material are openly available at Zenodo,
%\url{https://doi.org/10.5281/zenodo.24922883}.
%
%
%\section*{Declaration of generative AI and AI-assisted technologies in the manuscript
%preparation process} During the preparation of this work, the author used generative AI in
%order to polish the text. After using this tool, the author reviewed and edited the content as
%needed and takes full responsibility for the content of the published article.

\section*{Acknowledgements} The author is grateful for financial support from the Israel
Science Foundation, Grant No. 332/24.

%% ===================== References =====================
\bibliographystyle{elsarticle-num}
\bibliography{inflow_advect}

\end{document}